\documentclass[conference]{IEEEtran}
\IEEEoverridecommandlockouts
\usepackage{cite}
\usepackage{amsmath,amssymb,amsfonts}
\usepackage{algorithmic}
\usepackage{graphicx}
\usepackage{textcomp}
\usepackage{xcolor}
\usepackage{subcaption}
\usepackage{pifont}
\usepackage{tabularx}
\usepackage{array}
\usepackage{float}
\usepackage{makecell}
\usepackage{placeins}
\usepackage{tabularx}
\usepackage{pifont} % for \ding
\def\BibTeX{{\rm B\kern-.05em{\sc i\kern-.025em b}\kern-.08em
    T\kern-.1667em\lower.7ex\hbox{E}\kern-.125emX}}
\begin{document}

\bibliographystyle{IEEEtran}
%%\bibliography{bibliography} % Change "references" to the name of your .bib file

\title{The Escalation Dynamics \\of Social Unrest and Protest\\
{\footnotesize \textsuperscript{}%Note: Sub-titles are not captured in Xplore and
%should not be used
}
}

%\author{\IEEEauthorblockN{1\textsuperscript{st} Sharma, Abhinav}
%\IEEEauthorblockA{\textit{School of Computer Science } \\
%\textit{University of Leeds}\\
%United Kingdom \\}
%\and
%\IEEEauthorblockN{2\textsuperscript{nd} Wellings, Thomas}
%\IEEEauthorblockA{\textit{School of Computer Science } \\
%\textit{University of Leeds}\\
%United Kingdom \\}
%\and
%\IEEEauthorblockN{3\textsuperscript{rd} Pournaras, Evangelos}
%%\textit{University of Leeds}\\
%United Kingdom \\}
%}

\author{
\IEEEauthorblockN{
Abhinav Sharma $^{1}$, Thomas Wellings $^{1}$, Evangelos Pournaras $^{1,2}$
}
\IEEEauthorblockA{
\textit{School of Computer Science, University of Leeds, United Kingdom $^{1}$}
\\
\textit{School of Energy Systems, LUT University, Lappeenranta, Finland $^{2}$}
}
}

\maketitle

\begin{abstract}

Understanding how social unrest escalates into protest remains an open question. A protest or social unrest is often treated as a single isolated event. But these events evolve through preceding stages, and the pathways through which grievances intensify may differ across domains. Understanding how this escalation unfolds is important for understanding social unrest dynamics broadly. This paper addresses this challenge using event sequences drawn from the GDELT dataset, tracing conflict through the CAMEO escalation ladder from Demand, Disapprove, Reject, Threaten to Protest (EventRootCode 10 - 14) across two domains: education and health. We identify events, remove duplicate-reporting media biases and apply sequence-type analysis, comparison of transition durations, and Kaplan-Meier survival analysis to characterize the structure and timing of escalation pathways. The dominant finding is that escalation follows a path-dependent logic: where a conflict begins on the escalation ladder shapes how quickly it reaches protest, but the strength and timing of that differ across domains. Both sectors show that two-stage sequences predominate and that disapproval is the most common entry point into conflict. Health-sector conflicts take longer to complete equivalent escalation paths, with the duration gap widening for longer sequences, and their likelihood of escalating to protest remains independent to the starting stage for most of their observed lifespan. Education-sector conflicts show the opposite pattern: an early and lasting pathway centered at the disapproval stage, visible within the first months of a conflict trajectory and sustained throughout. These results show that protests reflect structurally distinct dynamics whose timing and triggers are shaped by the domain in which conflict unfolds.

\end{abstract}


\section{Introduction}

Social unrest rarely erupts without warning. Before a protest reaches the streets or a strike shuts down a hospital, there is typically a longer sequence of events: demands made and ignored, grievances registered and dismissed, threats issued and met with silence. These earlier stages seldom reach the mainstream media, which tends to cover unrest only once it has become visible enough to be newsworthy. By then, the window for earlier, less costly alliance or resolution has usually already closed.

This paper is motivated by that gap. During the COVID-19 pandemic, the world witnessed cascading failures in health systems across countries, such as shortages of beds, equipment, medicines, and oxygen, as well as expired supplies and staff working without adequate protection. These failures could be attributed to negligence or mismanagement at the operational level. But several of the underlying problems had been flagged long before they became crisis: demands made by frontline workers for better facilities, requests for resources that weren't heard, rejections of proposed reforms that accumulated into larger grievances \cite{willis2021covid, Craveiro2024IndustrialActions }. Because these earlier signals rarely make it into the news cycle, they tend to be underestimated by policymakers, researchers, and the public, at least until they crystallize into protest or strike action that can no longer be ignored. The same observation can be made about education sector. When schools and universities closed, institutions were forced into an abrupt transition to online learning \cite{goudarzi2023sudden} for which most were unprepared, lacking adequate digital infrastructure, trained staff, and workable frameworks for online assessment and examination. These were not new problems: they were pre-existing deficits that teachers and students had long flagged, but that institutions had not addressed before the crisis made a response inevitable. The disruption generated sustained unrest over working conditions, resource provision, and institutional responsiveness across several countries during and after the COVID period. As in health unrest, it had its roots in demands made long before the pandemic made them impossible to ignore.

This raises a question that existing research has not fully answered: what does the pathway to protest actually look like, and how does it vary across institutional contexts? Most people encounter social unrest only at its most visible stage, i.e. when it becomes a headline. But the protest that makes the news is the endpoint of a process, not its beginning. Understanding that process requires looking at the full sequence of events that precede it, not just the outcome.

To address this challenge, we draw on the Global Database of Events, Language, and Tone (GDELT), which offers the scale of coverage which is well suited for this task. It monitors news media from nearly every country, in over 100 languages and updated every 15 minutes and has been used to study everything from armed conflict to political unrest. Its event-level structure, coding millions of discrete events each year, making it possible to trace the same conflict as it moves through successive stages rather than treating it as a single reported occurrence \cite{leetaru2013gdelt}. GDELT systematically codes media-reported conflict events worldwide using the Conflict and Mediation Event Observations (CAMEO) coding scheme. CAMEO distinguishes five escalating classes of conflict-relevant action, Demand (ERC 10), Disapprove (ERC 11), Reject (ERC 12), Threaten (ERC 13), and Protest (ERC 14), providing a structured empirical vocabulary for tracing the progression from early-stage grievance to visible collective action. 

Using GDELT data, we analyze sequences of these events within conflict stages across two policy domains: education-sector and health-sector unrest \cite{sari2025social}. Education and health represent different institutional settings for conflict, and organizational theory gives this difference a specific shape. Schools are loosely coupled systems \cite{weick1976educational}: classrooms, families, and administrators are connected, but only weakly and intermittently, so a dispute arising in one part of the system is not automatically absorbed or redirected by the rest of it. It tends to surface directly and publicly, carrying forward whatever character it had at the outset \cite{Lyon0722-12437R2}. Health systems sit closer to the opposite end of this spectrum. Clinical decisions are embedded within dense structures of professional oversight and regulatory review, which function as gatekeeping mechanisms \cite{lipsky1980street}: front-line institutional actors intercept and process grievances as a matter of course, largely irrespective of how severe or mild the original complaint was \cite{irimu2018tackling}. This is consistent with medicine's character as a self-regulating profession, structurally buffered from lay grievance by its own internal chains of accountability \cite{freidson1970profession}. Comparing the two allows us to ask whether the dynamics of escalation are consistent across sectors, or whether the institutional environment in which a conflict unfolds shapes how quickly it reaches protest.

While popular understandings of social unrest focus on dramatic, attention-grabbing events, unrest in reality unfolds across a broad spectrum of intensity and visibility. Extensive theoretical work has sought to explain what motivates collective action, emphasizing structural factors such as social, political, and economic conditions \cite{McAdam1982, Tarrow1994, PivenCloward1977, Tilly1978} and cultural and social-psychological elements including grievances, ideology, and emotion \cite{Gamson1982, MorrisMueller1992, JohnstonKlandermans1995}. This literature has deepened our understanding of why people protest, but has paid comparatively less attention to the sequential structure of how they get there, the observable stages through which a conflict passes on its way from initial grievance to overt collective action.

Our analysis addresses this gap. We apply sequence-type analysis, transition duration comparisons, and Kaplan-Meier survival analysis to characterize not just whether escalation occurs, but how it is structured in time. If the stages that precede protest are detectable and systematic, then the conditions under which early-stage grievances are more or less likely to escalate and become identifiable in advance are a possibility. This possibility has direct relevance for anyone with an interest in understanding the dynamics of unrest events and understanding disputes for better planning and alliances for quicker resolution.

\section{Related Work}

In this review of the literature, we begin by comparing previous work and then introducing classical social movement theory, which offers a theoretical understanding of why protest unfolds. Next, to contextualize our research, we focus on the role of big data and its limitations. We then address the evolution of protest and the CAMEO coding system utilized within this research. 

\begin{table}[H]
\centering
\scriptsize
\caption{Comparison of previous work}
\label{tab:my_table}
\setlength{\tabcolsep}{1pt} % default is 6pt
\begin{tabularx}{\linewidth}{*{5}{>
{\centering\arraybackslash}X}}
\hline
Previous work &
\makecell{Stages} &
\makecell{Bias\\handling} &
\makecell{CAMEO \\ usage} &
\makecell{Media \\frequency} \\
\hline
Protest prediction review\cite{zhao2021event} & \ding{55} & \ding{55} & \ding{55} & \ding{55} \\

HMM unrest modelling \cite{qiao2017predicting} & \ding{51} & \ding{55} & \ding{51} & \ding{55} \\

ML unrest prediction \cite{galla2018predicting}  & \ding{55} & \ding{55} & \ding{51} & \ding{55} \\

GDELT vs ICEWS comparison \cite{ward2013comparing}  & \ding{55} & \ding{51} & \ding{55} & \ding{51} \\

ICEWS event forecasting \cite{boschee2015icews}  & \ding{55} & \ding{51} & \ding{55} & \ding{51} \\

Our work & \ding{51} & \ding{51} & \ding{51} & \ding{51} \\
\hline
\end{tabularx}
\end{table}

Table 1 compares some significant prior studies related to social unrest domain. The comparison is done on key methodological dimensions relevant to the research. These dimensions capture different aspects related to how protest-related data has been analyzed in the literature. “Stages” represents whether a study conceptualizes unrest as a multi-stage process rather than a single outcome. “Bias handling” refers to whether studies acknowledge and attempt to mitigate limitations in the Big Data event datasets. “CAMEO” indicates whether the study uses structured CAMEO event coding to categorize and analyze protest dynamics. “Media frequency” specifically considers whether studies account for distortion coming from repeated media coverage by various media houses of the same event. From the table, we can observe that while various studies address different aspects, our study fills the gaps identified and addresses all the key methodological dimensions.

\subsection{Social Movement Theory}

There is not a single theoretical understanding related to the development of social movements~\cite{scott2023ideology}, reflecting their complex nature. Despite this, the body of literature is well-established, with several dominant theories seeking to explain citizen participation in protest events. These theories often focus on using structural factors to explain the occurrence of protest, such as social, political, and economic conditions~\cite{McAdam1982, Tarrow1994, PivenCloward1977, Tilly1978}. Another theoretical perspective places emphasis on the importance of resources such as time, money, and organizational skills~\cite{mccarthy1977resource}. In such an understanding, social movements are more likely to succeed when they are able to access external support and are well-organized, which highlights the role of planning and alliances.   

Other theorists take a cultural approach, emphasizing social-psychological elements such as grievances, ideology, and emotions~\cite{Gamson1982, MorrisMueller1992, JohnstonKlandermans1995}. This cultural perspective highlights the importance of shared beliefs and values, which can unify individuals within a protest group and inspire collective action. For example, Gamson~\cite{Gamson1982} argues that social movements often arise from a sense of injustice, where collective grievances are articulated through a shared ideology. Such an understanding links closely to framing theory, which offers insight into how social movements shape and communicate their message to resonate with wider societal values~\cite{snow1988ideology}.

It should be noted that the social and cultural factors that drive social movements are not necessarily universal and can be impacted by the type of grievance, values that drive collective action, and the organizational context in which mobilization occurs~\cite{williams2004cultural}. The level of organization involved in a movement is also important, as established networks such as trade unions or civic groups may support more coordinated forms of action, while weaker organizations may lead to more spontaneous or fragmented mobilization~\cite{andretta2016participants}. Similarly, the opportunities in the institution and political system can shape how movements develop, what strategies they adopt, and the limit to which they can challenge existing power structures~\cite{kriesi1996organizational,tarrow1998power}. Therefore, social movements should be understood through the interaction between grievances, organizational capacity, and socio-political conditions.

Social movement theory offers key understanding for protest evolution, but inconsistent perspectives and limited empirical support pose challenges. This research addresses this gap by empirically analyzing protest stages, by focusing on protest dynamics that provide more understanding of how protests unfold.

\subsection{Big Data on Social Unrest}

In recent years, big data has become an increasingly prominent resource for studying social unrest, offering a scale and coverage that traditional survey or archival methods cannot match. A systematic review by Zhao et al.~\cite{zhao2021event} provides a useful overview of this literature, but also highlights a significant limitation: the majority of existing work treats unrest as a binary outcome, asking whether a protest occurs rather than examining the stages through which it develops. As a result, the nuanced and often extended process by which grievances escalate into collective action has received comparatively little empirical attention.

GDELT has established itself as one of the most widely used data sources in this field, drawing on roughly 1.4 billion global news articles from sources dating back to 1979 \cite{liu2024war}. Updated at 15-minute intervals, it captures real-time information about events worldwide, including their location, participants, and contextual details. Alongside GDELT, there has been the advent of purpose-built protest databases to study specific forms of collective action. The Leeds index of Platform Labour Protest is one such example that catalogues platform workers' protests worldwide and has revealed systematic regional variation in protest causes and strategies \cite{stuart2023labor}. Despite its breadth, the application of GDELT in existing research has largely mirrored the broader trend identified by Zhao et al.: studies have concentrated on whether unrest occurs, rather than on the trajectory of events leading up to it.

This gap is where our study is motivated. Existing work shows the conditions under which protest becomes likely, but comparatively little about what actually happens in the lead-up to it \cite{zhao2021event}. The stages a conflict passes through, the time it spends at each one, and whether its eventual trajectory is shaped by where the event started are questions that are largely unexplored.

\subsection{Protest Evolution and CAMEO Codes}

The evolution of protests is a complex process, and while some academics have theorized that protests often escalate through a series of stages \cite{wall1995conflict, clark2014handbook}, the actual dynamics of protest development remain challenging to characterize and understand. Although protest evolution is rarely linear, research suggests that unrest events typically escalate in intensity and scope as they progress\cite{clark2014handbook}, with the trajectory and outcomes often affected by the methods employed by a protest movement, nonviolent campaigns, for example, have historically achieved their goals at roughly twice the rate of violent campaigns over the same period~\cite{chenoweth2011why}. The specific pathways of protest development can vary significantly depending on social, political, and cultural contexts, making generalizations about their progression difficult. Given this complexity, it is crucial to categorize the potential stages that an unrest event may go through, reflecting their varying levels of intensity. This categorization may offer researchers a framework to track the potential for escalation, while acknowledging the inherent unpredictability of social movements.

CAMEO codes offer a systematic categorization of the stages that an unrest event may go through~\cite{schrodt2008cameo}. In the context of the GDELT project, CAMEO codes play an important role in organizing and interpreting the vast amounts of information harvested from global news media. CAMEO codes provide a uniform schema for comparing and analyzing these events. Several research papers have used CAMEO codes for their analysis. Qiao et al. \cite{qiao2017predicting} presents a hidden Markov model based framework that leverages large-scale digital historical events from GDELT to analyse the transitional process of social unrest event development, with the CAMEO coding scheme as basis for determining the stages of protest. In addition, Galla and Burke \cite{galla2018predicting} employ machine learning techniques to predict major social unrest events, analysing factors that lead to large-scale unrest in the United States, using CAMEO codes as a basis for categorization. 
For our research, we have utilized CAMEO codes 10-14. Each stage marks a different point in how far a grievance has moved from words to action. A Demand (10) is a request for something to change. Disapprove (11) is open criticism or condemnation of the other party, without yet refusing to deal with them altogether. Reject (12) is the formal refusal where talks break down, a request is turned down flat. Threaten (13) raises the stakes further, signalling that some harmful action is coming if things don't change. Protest (14) is collective public action, such as people taking to the streets rather than making their case through statements alone \cite{CAMEO2012}. CAMEO codes reflect the type of event that is being studied. The exclusion of other CAMEO root codes (below 10 and above 14) in this study is deliberate and methodologically justified. Lower-level codes (1-9) primarily capture routine political and diplomatic interactions that, while important in the broader political landscape, do not directly relate to the escalation dynamics of protests. Higher-level codes (15 and above) typically represent more extreme forms of conflict, including violence and military actions, which fall outside the scope of our focus on non-violent protest evolution.

\begin{figure}[H]
    \centering
    \includegraphics[width=0.5\textwidth]{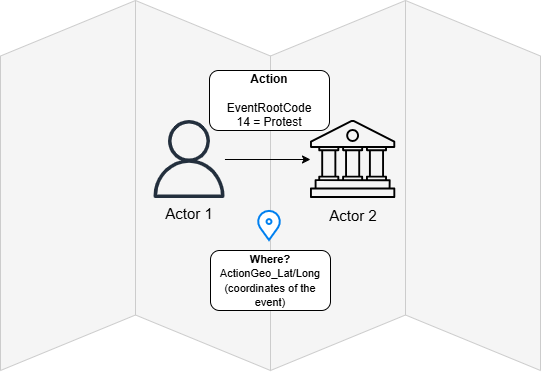}
    \caption{Overview of methodology}
    \label{fig:my_image}
\end{figure}

\section{Methodology}

\subsection{Data Source}

The Global Database of Events, Language and Tone (GDELT) Project monitors print, broadcast, and online news sources worldwide, extracting and coding reported events in near real-time. Each record in the GDELT Event 2.0 dataset corresponds to a unique reported event and encodes information about the actors 
involved, the geographic location, the type of action taken, and the intensity of media coverage. Events are classified using the Conflict and Mediation Event Observations (CAMEO) coding scheme \cite{leetaru2013gdelt,  schrodt2008cameo}, a well-established hierarchical taxonomy that distinguishes over 300 categories 
of socio-political action.

We draw on GDELT data spanning 2015 to 2022, a period that encompasses the years immediately before, during, and following the COVID-19 pandemic. The lower bound (2015) reflects both substantive and data integrity considerations. By late 2022, most countries had formally ended the pandemic-era emergency measures. Both health and education sectors had returned to normal operational function, making this a natural point at which to treat the pandemic episode as analytically complete. While this was the end to pandemic emergency measures and a return towards normalcy, the advent of Large Language Models (LLMs) generated news introduced biases in media derived datasets at a scale which did not exist in earlier years\cite{fang2024bias}, suggesting that the volume of AI-generated content in news outlets increased substantially from that point \cite{ansari2025echoes}. Hence, our choice of period of data provides a better data quality, covering before, during and after pandemic and also negating the effect of advent of LLM generated articles.

In our analysis we focus on non-violent events coded from EventRootCodes 10 through 14 and focus on two policy domains: health sector and education sector. These are identified using the actor code fields in the dataset, which classify actors into domain-specific categories including health-related entities such as hospitals, medical personnel, and health ministries, and education-related entities such as schools, teachers, and universities. 

\subsection{Grouping and Sequence Construction}

To study how conflict evolves over time, we organize individual events into conflict groups, as illustrated in Fig. ~1. Each conflict group, groups together events that share the same pair of actors and geographic location, on the assumption that events reported by different news outlets with the same actor identities and coordinates are likely to refer to the same underlying conflict. This conflict grouping approach follows 
established practice in event-data research \cite{keertipati2014multi}.

Because GDELT ingests news from multiple sources simultaneously, a single real-world event is frequently reported by several outlets and appears multiple 
times in the dataset. To control for this media saturation effect \cite{mccombs1972agenda}, we retain only the first occurrence of each EventRootCode within a conflict group, ordered chronologically. This produces a deduplicated sequence of escalation stages for each conflict group, capturing the 
first time each type of action was recorded rather than every subsequent media report of the same action.

From this sequence, we extract the longest increasing sequence of EventRootCodes, that is, the longest unbroken sequence in which each code is higher than the one before it. This operationalizes escalation as a progressive, uninterrupted movement up the conflict ladder from lower-intensity actions such as demands and disapprovals toward higher-intensity actions such as threats and protest. For example, a raw sequence such as Demand, Disapprove, Demand, Reject, Disapprove, Threaten, Protest (10, 11, 10, 12, 11, 13, 14) contains a longest increasing sequence of Demand, Disapprove, Reject, Threaten, Protest (10, 11, 12, 13, 14), discarding the intervening repeated events while preserving the evidence of sustained escalation. For a conflict group to be included in the analysis, it must contain at least two distinct EventRootCodes, ensuring that every group in our sample carries a meaningful escalation signal rather than representing a single isolated action.

To ground this extraction process in a real example, consider two disputes that fall within our study's window. In UK higher education, staff in the 2018 UCU pension dispute demanded that universities reverse cuts to their pension scheme (Demand). Universities in the UK disputed the union's claims and defended the reforms (Disapprove). A compromise brokered by Acas (Advisory, Conciliation and Arbitration Service) was put to members, who voted it down (Reject). UCU then threatened to extend strikes into the exam period (Threaten). Strikes followed at universities across the country, disrupting students and staff (Protest) \cite{ucu2018strikes}. A similar pattern appears in health: in 2015, the UK government proposed new contract terms for junior doctors (Demand) \cite{commonslibrary2016juniordoctors}. The BMA (British Medical Association) warned the changes threatened patient safety and doctor's wellbeing (Disapprove). Talks broke down, and doctors voted to reject the contract (Reject) \cite{commonslibrary2016juniordoctors}. The government said it would impose the contract regardless (Threaten). Strikes followed in early 2016 (Protest). Even after a revised deal was reached in May 2016, members rejected it again in a later referendum, once more moving back a stage after the dispute had appeared resolved.

\subsection{Analytical Approach}

We apply three coordinated analyses to the resulting escalation sequences. The first examines the distribution of sequence types across both domains, illustrating which escalation paths are most common and how their frequency decays with length. The second compares the time elapsed between consecutive 
stages of escalation, both within each domain and across the two domains, using a Mann-Whitney U test to establish whether observed differences are significant or not. The third applies Kaplan-Meier survival analysis to estimate the probability that a conflict group escalates to protest as a function of time, stratified by the stage at which the conflict begins. 
Together, these three analyses characterize not only the structure of escalation pathways but also their tempo and the degree to which the starting point of a conflict shapes its subsequent trajectory.

\section{Results}

\subsection{Escalation trajectory}

\begin{figure*}[!t]
    \centering

    \begin{subfigure}{\textwidth}
        \centering
        \includegraphics[width=\textwidth]{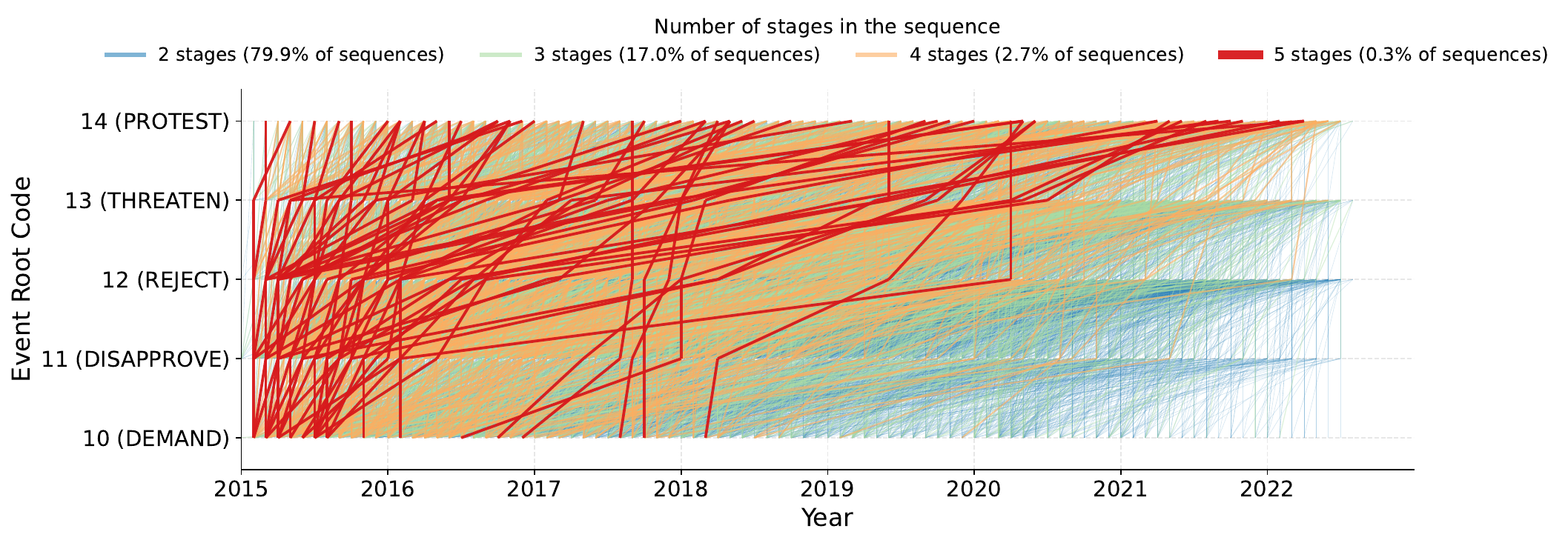}
        \caption{Health unrest event flow from Demand to Protest over the observed period.}
        \label{fig:flow_hlh}
    \end{subfigure}

    \vspace{0.5em}

    \begin{subfigure}{\textwidth}
        \centering
        \includegraphics[width=\textwidth]{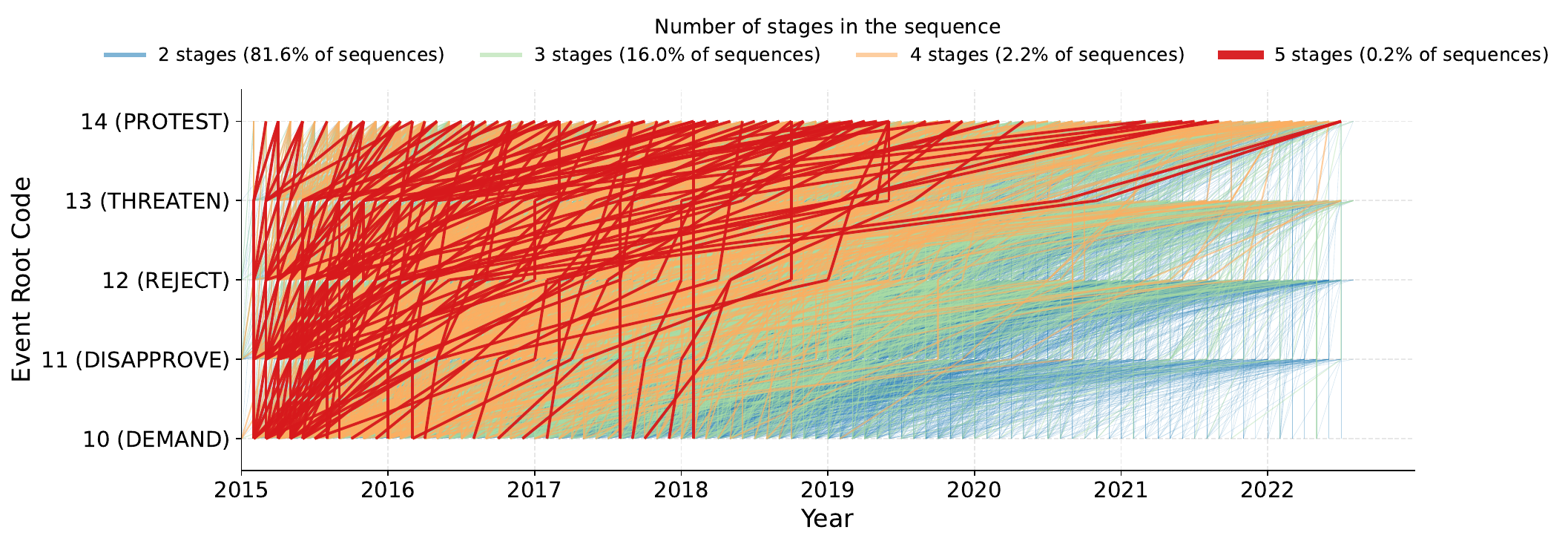}
        \caption{Education unrest event flow from Demand to Protest over the observed period.}
        \label{fig:flow_edu}
    \end{subfigure}

    \caption{Flow of increasing unrest event sequences over time for the health and education domains. Sequences with more stages are drawn thicker and more opaque.}
    \label{fig:flow_plots}
\end{figure*}

After applying the methodology, to characterize the composition of the escalation pathways in each domain, we calculated the types of sequences in each domain. We classified every qualifying sequence by its stage composition. The education-sector (EDU) domain yielded 46,180 qualifying sequences, and the health-sector (HLH) domain yielded 17,098. Figure 3(a) shows the share of each sequence type in both domains, grouped by sequence length whereas the Figure 3(b) shows the difference between distribution of the two domains in percentage points (EDU minus HLH).

The two domains share a common structural foundation. Short sequences dominate both: two-stage sequences make up 81.6\% of EDU sequences and 79.9\% of HLH sequences, three-stage sequences 16.0\% and 17.0\%, four-stage sequences 2.21\% and 2.75\%, and the full five-stage ladder (10→11→12→13→14) is 0.22\% (n=102) and 0.33\% (n=56). Disapproval (ERC 11) is the dominant entry point in both, opening 59.0\% of EDU sequences and 58.7\% of HLH sequences, with demand (ERC 10) opening 31.1\% and 31.2\% respectively. Figure 2 clearly shows the flow of these sequences over time, with thicker and darker lines denoting sequences with more stages and confirms that the sequences with more stages are rare in both domains.

\begin{figure*}[h]
    \centering

    \begin{subfigure}{0.495\linewidth}
        \centering
        \includegraphics[width=\linewidth]{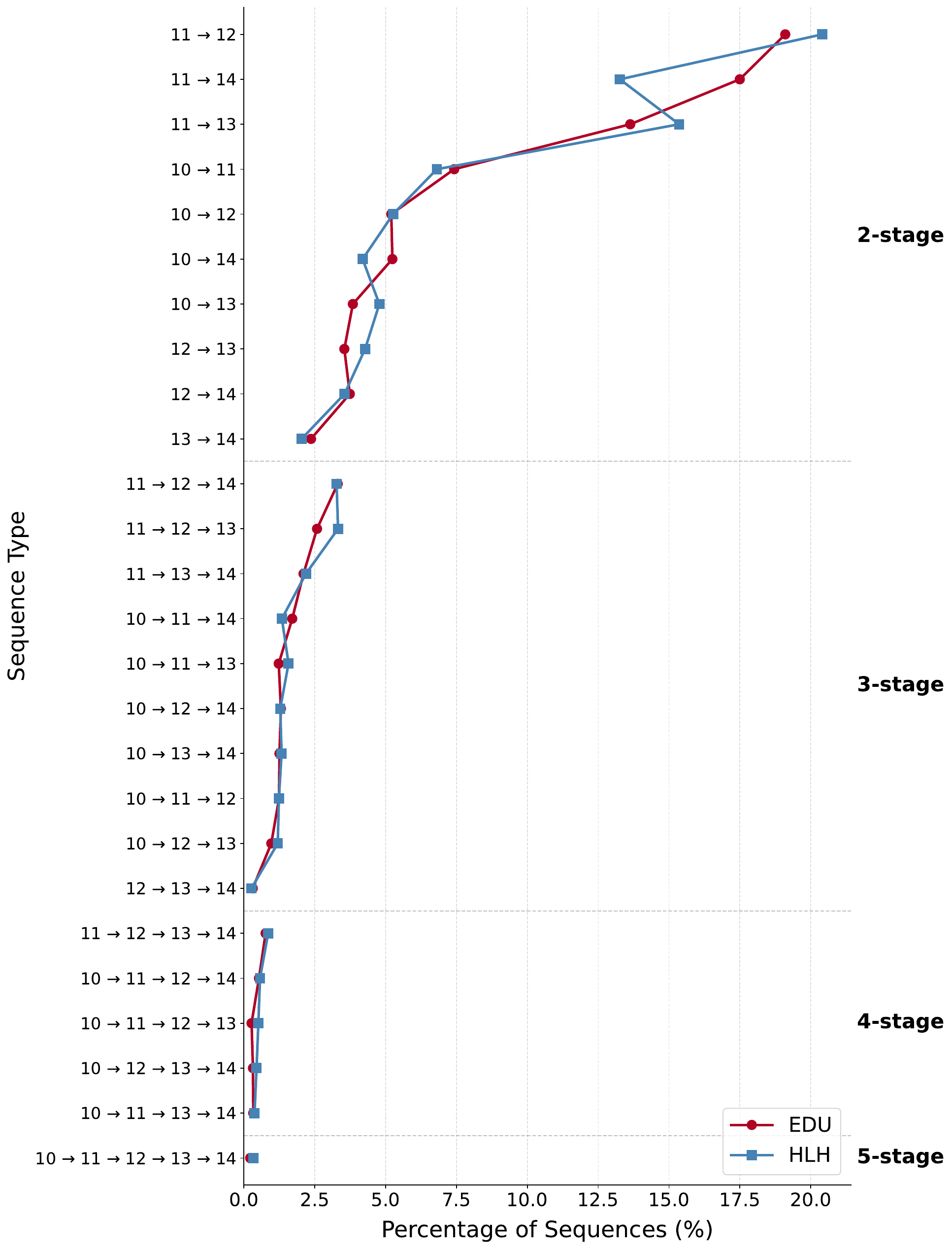 }
        \caption{Distribution of sequences in the education and health domain}
        \label{fig:distribution_hlh}
    \end{subfigure}
    \hfill
    \begin{subfigure}{0.495\linewidth}
        \centering
        \includegraphics[width=\linewidth]{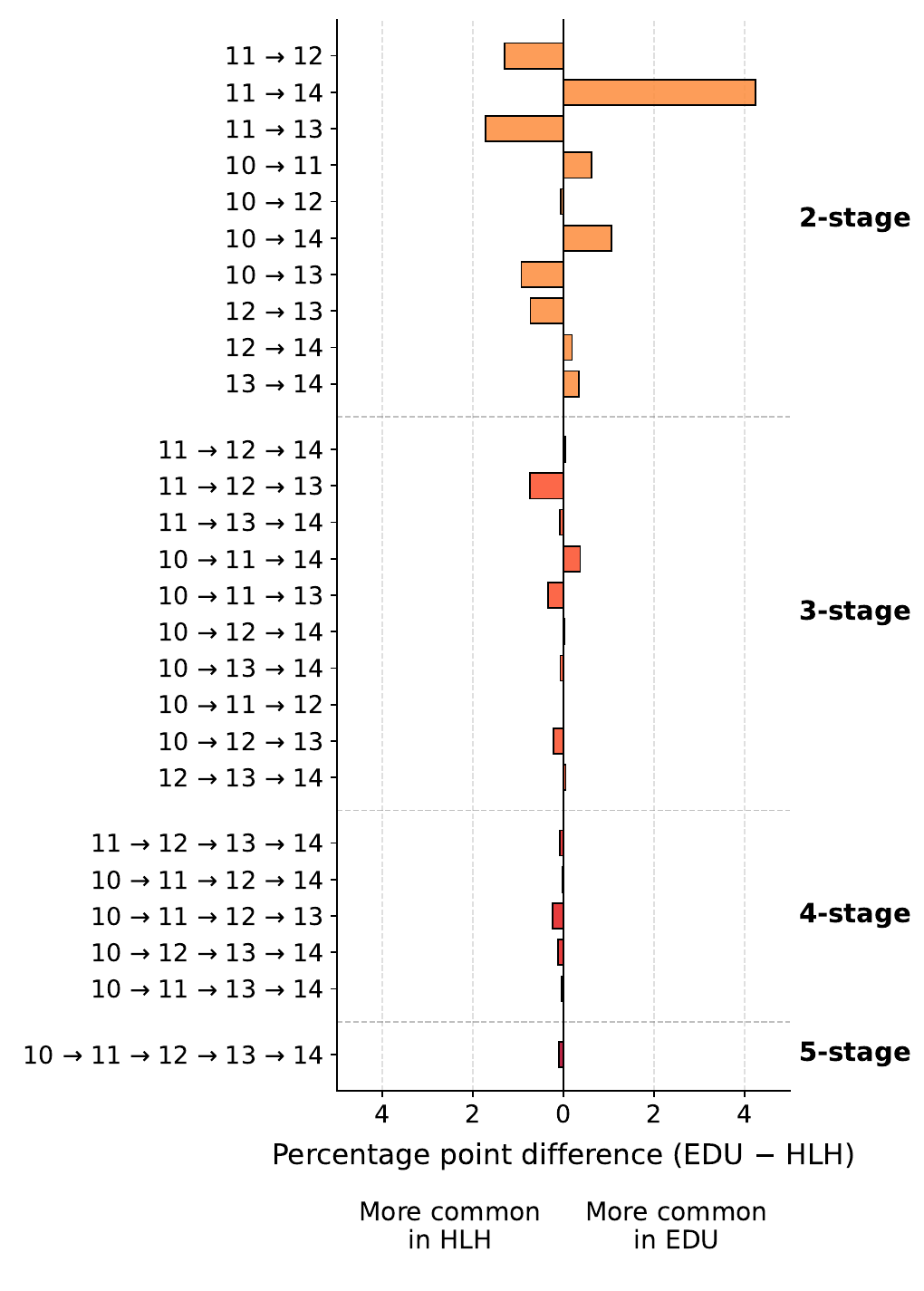}
        \caption{Percentage point difference (EDU - HLH)}
        \label{fig:second_figure}
    \end{subfigure}

    \caption{Distribution of increasing sequences. ERC codes: 10 = Demand, 11 = Disapprove, 12 = Reject, 13 = Threaten, 14 = Protest.}
    \label{fig:combined_distribution}
\end{figure*}

The domains differ in how they end. Across all sequences, 40.98\% of EDU pathways end in protest against 35.27\% of HLH pathways, a difference that is statistically significant ($\chi^2 = 170.3, df=1, p<.001$). Conditioning on the shared entry point does not change this result, of sequences opening at disapproval, 40.13\% reach protest in EDU compared with 33.37\% in HLH.

The reason for the gap is visible in the sequence types, and it is the central finding of this subsection. If a conflict group at a given stage either take one step up the ladder or jumps straight to protest, then the EDU groups are the ones that take the jump more often, and HLH groups tend to take the step rather than jump or skip an intermediate stage. The two-staged sequences that end in protest (14) are more common in EDU as Figure 3(b) shows 11$\rightarrow$14 is 4.2 percentage points more common accounting for about three-quarters of the total 5.7 point gap of two-staged sequences ending in protest. In contrast the two staged sequences that end in threaten (13) and reject (12) are all more common in HLH. Starting from demand, EDU shows a protest-to-threaten ratio of 1.36:1, compared to 0.88:1 for HLH. Starting from disapproval, the pattern holds: 1.28:1 for EDU against 0.86:1 for HLH. Starting from reject, EDU narrows to 1.05:1, while HLH remains at 0.83:1. The pattern survives into longer sequences as well. Among three-stage pathways, EDU shows a 14-to-13 ratio of 1.28:1, while HLH sits close to parity at 0.98:1.

This can be seen in how sequence frequency changes with the size of the jump. In HLH, the fall-off is orderly. Among sequences starting at demand, the counts decline steadily as the destination gets further away: 6.8\% for 10$\rightarrow$11, 5.3\% for 10$\rightarrow$12, 4.8\% for 10$\rightarrow$13 and 4.2\% for 10$\rightarrow$14. In EDU, the same series runs 7.4\%, 5.2\%, 3.8\% and 5.2\%, and the last value rises rather than falls. In health-sector the escalation ladder behaves like a ladder, with each stage harder to reach than the last. In education-sector, conflicts are drawn towards protest early and often skip threaten stage.

What the distribution alone cannot tell us is whether education-sector disputes move faster in general, or whether disapproval itself functions differently as a trigger for mobilization. The time-gap comparison in Subsection B and the survival analysis in Subsection D address both questions.

\begin{figure*}
    \begin{subfigure}{0.49\textwidth}
        \centering
        \includegraphics[width=\textwidth]{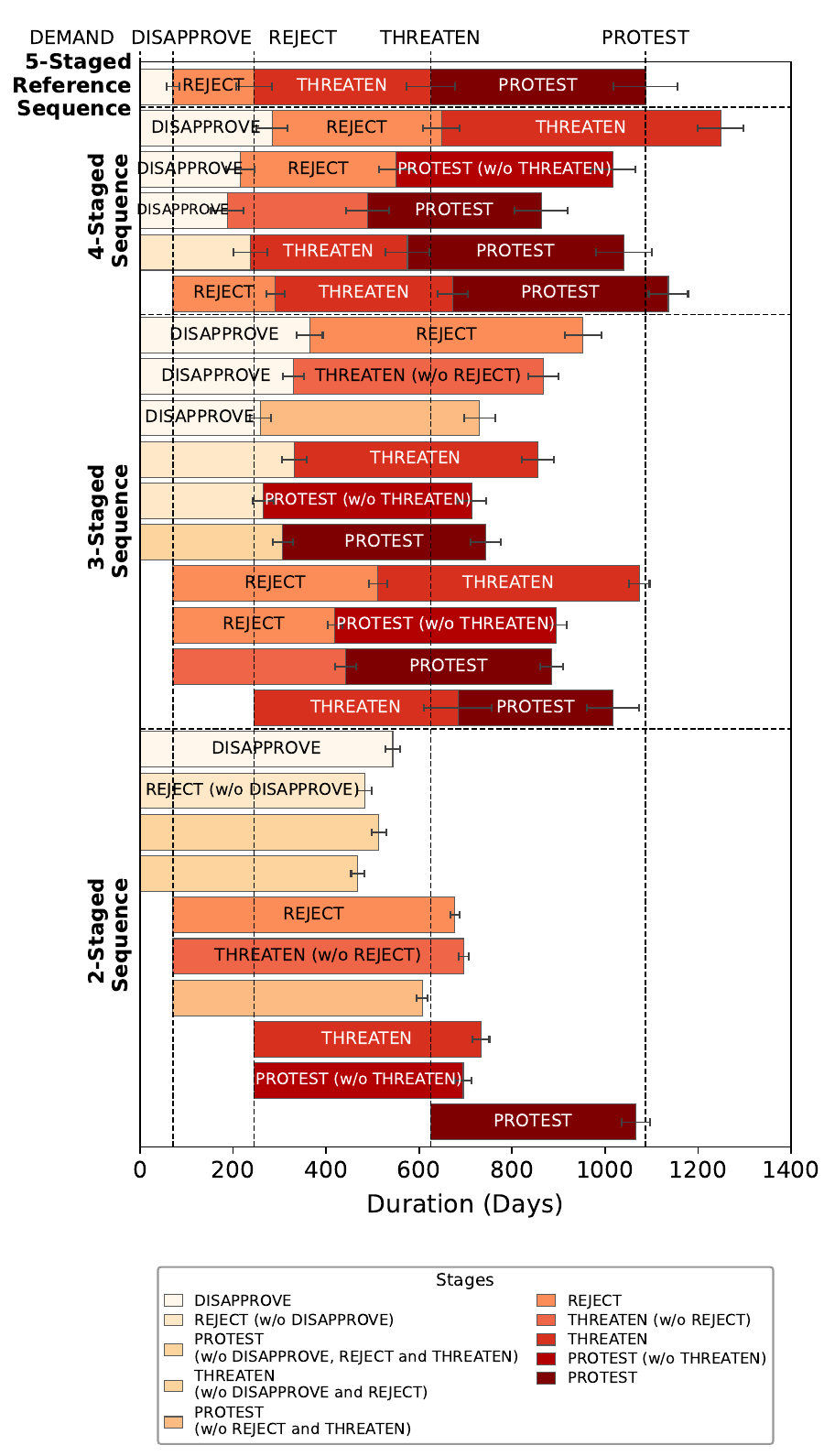}
        \caption{Time taken by Health unrest events compared to the longest sequence.}
        \label{fig:timegap_hlh}
    \end{subfigure}
    \hfill
    \begin{subfigure}{0.49\textwidth}
        \centering
        \includegraphics[width=\textwidth]{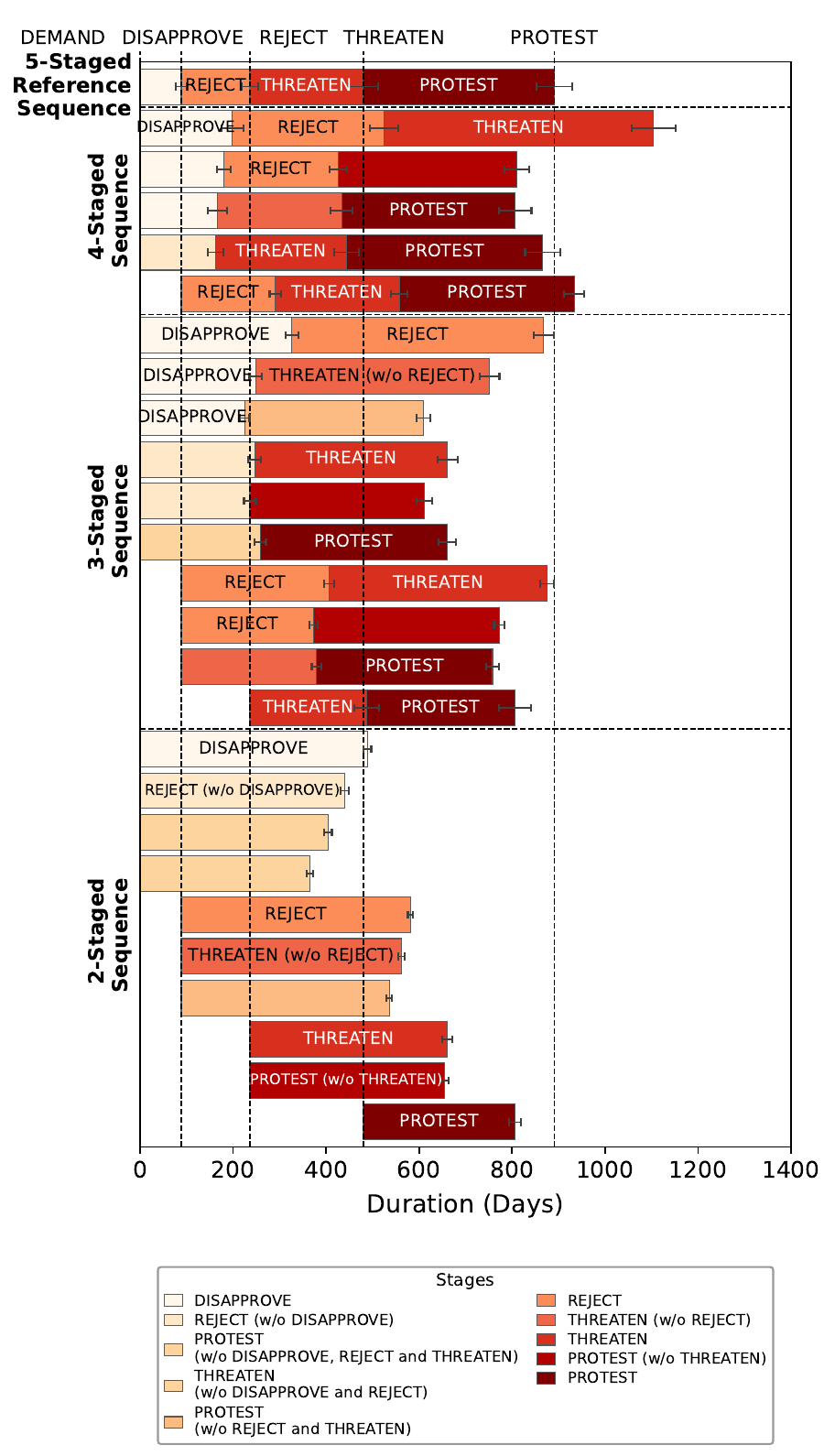}
        \caption{Time taken by Education unrest events compared to the longest sequence.}
        \label{fig:timegap_edu}
    \end{subfigure}

    \caption{Plots showing the time taken by unrest event sequences for health and education domains.}
    \label{fig:supplementary_plots}
\end{figure*}

\subsection{Temporal Analysis}

\begin{figure*}[h]
    \centering

    \begin{subfigure}{0.48\linewidth}
        \centering
        \includegraphics[width=\linewidth]{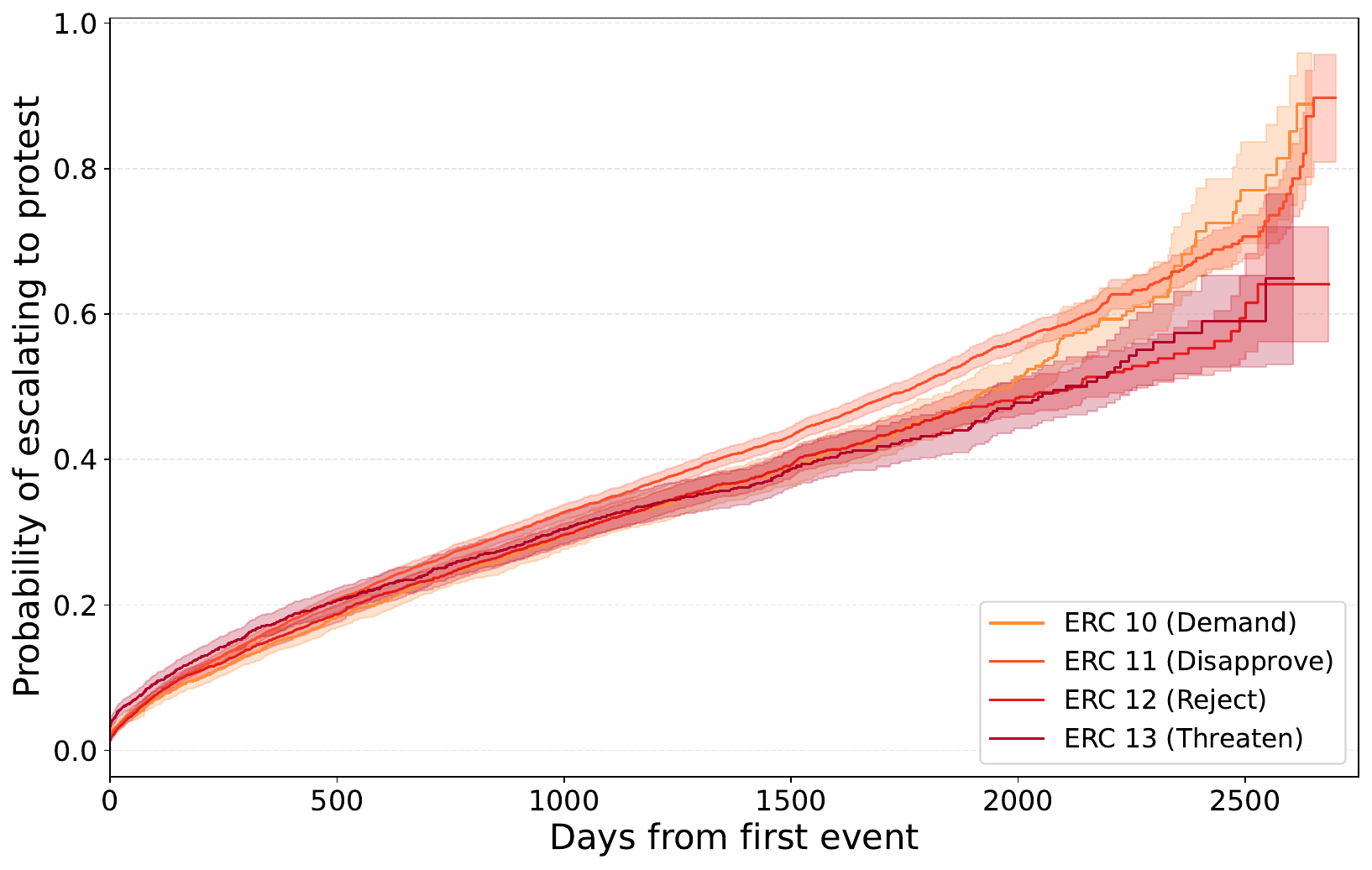}
        \caption{Health unrest events}
        \label{fig:distribution_hlh}
    \end{subfigure}
    \hfill
    \begin{subfigure}{0.48\linewidth}
        \centering
        \includegraphics[width=\linewidth]{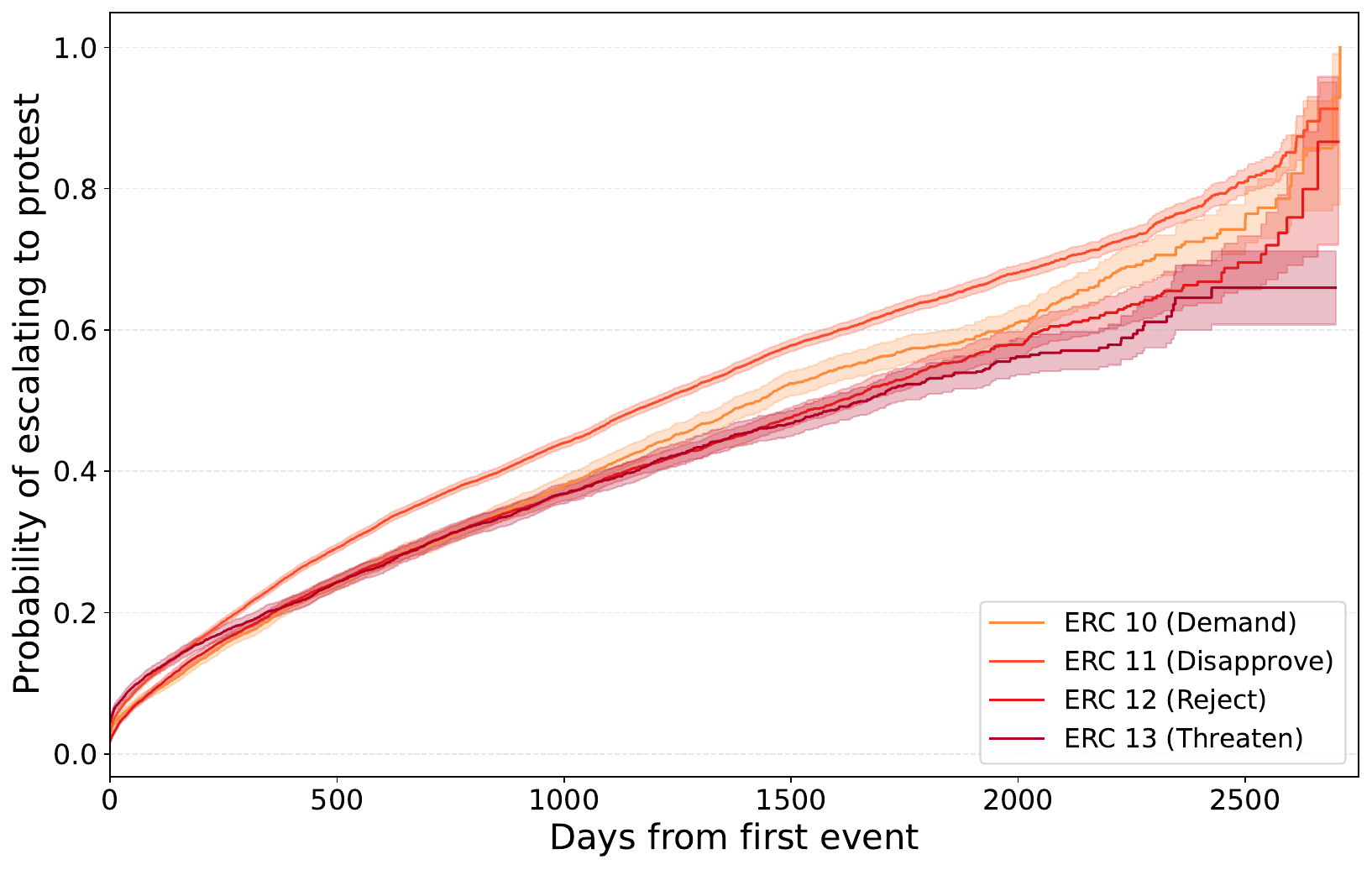}
        \caption{Education unrest events}
        \label{fig:second_figure}
    \end{subfigure}

    \caption{Cumulative probability of escalation to protest by starting stage}
    \label{fig:combined_distribution}
\end{figure*}

Having established the structure of escalation sequences, we turn to how long they take to unfold. For each qualifying conflict group, we compute the elapsed days between consecutive EventRootCode pairs within each of its strictly-increasing run, and use these to derive (i) the total duration of the complete sequence and (ii) the duration of each constituent pairwise transition. Figure 4(a) (HLH) and Figure 4(b) (EDU) shows the mean transition durations for every qualifying sequence of two to four stages, aligned with the full five staged reference sequence at the top. Each bar shows one sequence type, the dotted lines show the starting point aligned with the reference sequence and stages a sequence skips are marked 'w/o'. A four - stage subplot for the time gap comparison showing every qualifying sub-sequence aligned against the four-stage sequence is provided in Figure 7 and 8 in the supplementary material.

Figure 4 shows this sequence by sequence. In the five-stage reference sequence, the full ladder takes 1,087 days in HLH against 891 in EDU. The 196-day difference arises mainly at Reject→Threaten (380 vs. 244 days), while the first transition, Demand→Disapprove, is slightly faster in HLH (70 vs. 89 days). All 26 sequence types present in both domains take longer in HLH (1.07 to 1.36 times as long), and the average difference grows from about 90 days for two-stage sequences to about 160 days for four-stage ones.

\textbf{Full-sequence duration}: We compared how long conflicts took to complete by testing education sector and health sector sequences of the same length against each other, using two-sided Mann-Whitney U tests on each group's actual duration. In the results, we found out that the HLH sequences took significantly longer to unfold than EDU sequences of the same length at every length we could test with adequate power, with effect size that grow as sequences get longer: r = .099 for two-stage sequences, r = .136 for three-stage, and r = .168 for four-stage (all $p < .001$). The five-stage comparison was not significant, but the difference pointed to the same direction as every other length.

The gap between domains is not a fixed amount that gets added once and carried forward. The gap widens as sequences get longer, so a four-stage health sector pathway accumulates more delay relative to its education sector counterpart than a two-stage one does. This widening gap is visible in Figure 4, where the health-sector timeline runs noticeably longer than its education-sector. This fits naturally with the survival results in subsection D, where health sector pathway-dependence effect doesn't show up until roughly 1,500 days in, whereas the education sector appears almost immediately, signalling that which stage the conflict begins at matters more in education sector compared to the health sector.

\textbf{Pairwise transition durations}: To see which specific transitions drive this gap, we re-ran the comparison at the level of individual EventRootCode pairs, pooling every instance of a given transition regardless of which sequence it appeared in. HLH durations exceeded EDU durations for all possible transitions, and all remained statistically significant. But the size of the difference wasn't the same everywhere. The biggest gaps show up in the transitions that either skip a stage or originate at the earliest stage, with 11→13 and the two Demand-origin multi-stage jumps (10→13 and 10→14) standing out in particular. The smallest gaps showed up in 10→11, 10→12 and 12→14 the single-step transitions in the middle of the ladder, though even these remain statistically robust. Taken together with the full-sequence results above, this suggests that the HLH slowdown is not spread evenly across the whole ladder. It is strongest in the multi-stage jumps, most notably those ending at Threaten (11→13 and 10→13), in line with Figure 4, where Reject→Threaten accounts for most of the gap in the reference sequence. Some version of the effect is detectable everywhere we looked.

\subsection{Geographic and domain level Consistency}

To assess whether the patterns documented above are driven by any single country dominance in the data, we disaggregated both the sequence distribution and time-gap analyses across three national contexts: the United States, the United Kingdom, and India. The United States accounts for the largest share of conflict groups in both domains (EDU: 19,671 sequences; HLH: 4,180 sequences), with the United Kingdom (EDU: 2,644; HLH: 1,052) and India (EDU: 3,173; HLH: 1,134) as seen in Figure 6 in the supplementary material, providing distinct comparisons.

The cross-national picture for the United States and the United Kingdom is very similar. Across two countries with very different educational and health systems, the domain-level patterns hold with little change: two-stage sequences predominate in both sectors, EventRootCode 11 (Disapproval) emerges as the dominant entry point, and the frequency of longer sequences decays at comparable rates. The time-gap comparison tells a parallel story, with health-sector conflict groups taking longer to traverse equivalent escalation paths than education-sector groups in both countries (Figure 9-14), independently replicating the aggregate difference reported in subsection B. This interpretation is also supported by similarities in their media systems: both the US and UK are broadly classified under Hallin and Mancini's "Liberal Model" \cite{hallin2004comparing}, and UK protest coverage has been found to follow reporting patterns similar to those documented in the US \cite{gruber2023uk}.

India presents an exception in the education domain. The most common EDU sequence in India is 11→14, with Disapproval escalating directly to Protest at 31.93\% of all Indian EDU sequences, substantially higher than in the US (14.62\%) or the UK (15.36\%). Indian education-sector conflicts thus bypass intermediate stages even more frequently than the aggregate pattern suggests, moving from public disapproval to open protest without passing through rejection or threat at a notably higher rate. This is consistent with the broader finding in Subsection D that disapproval operates as a mobilization trigger in education-sector conflicts, and suggests that this trigger may fire particularly quickly in the Indian context, though we note that India's television news landscape has been characterized as strongly commercialized and driven toward sensational, breaking-news coverage \cite{thussu2007news}, so some part of this gap may reflect reporting intensity rather than a purely behavioural difference.

We also ran the analysis on the dataset containing all domains and not just education or health sector events. The sequence distribution shows a consistent feature where two-stage sequences dominate, while full five-stage sequences are the least frequent. The temporal analysis also shows that the escalation ladder unfolds stage by stage, and sequences that skip an intermediate stage complete over a correspondingly shorter time. The survival analysis, which we will discuss in detail in the next subsection, shows a contrast compared to both the education and health sector; here, in all domains, the events starting with demand and disapprove tend to reach protest quicker compared to the ones starting with threaten or reject. These results provide an overall view of unrest escalation across all domains (Figures 15 and 16 in the supplementary material).

\subsection{Survival Analysis: Time to Protest}

The preceding sections show that EDU and HLH differ both in the pathways conflicts traverse and in how long those pathways take. Here we ask a question: does the stage at which a conflict begins shape its likelihood of eventually reaching protest, and does that relationship look the same in both domains? We use Kaplan-Meier survival analysis, stratified by starting EventRootCode (10 through 13), with escalation to EventRootCode 14 as the event of interest. Figure 5a (HLH) and Figure 5b (EDU) plot the resulting survival curves, where the y-axis gives the probability that a conflict group has escalated to protest by day t.

In education sector conflicts, the four starting-stage curves look almost the same at first. By roughly day 100-200, the Disapproval curve breaks away from the other three, and the gap widens steadily from there and it stays highest for most of the observation window. By day 2,500, conflict groups starting at Disapproval have around 77\% probability of having escalated to protest, against around 62-66\% for groups starting at Demand, Reject, or Threaten, three stages that stay close to one another throughout. The log-rank test confirms this is statistically significant ($\chi^2 = 265.0$, $p = 3.77 \times 10^{-57}$). Disapproval proves to be the stage in education sector where if an event starts it tends to escalate to protest quicker compared to if it starts at any other stage.

In health sector conflicts, for roughly the first 1,200 days, the four curves sit essentially on top of one another, confidence bands overlapping throughout. Separation only begins roughly after 1,500 days with disapproval moving slightly above the others. The log-rank test still finds this significant ($\chi^2 = 28.9$, $p = 2.39 \times 10^{-6}$), so the effect is statistically significant, but it is an order of magnitude weaker than in the education sector, and its timing is the inverse: where education sector pathway dependence appears immediately and persists, health sector shows no effect for years.

Both domains show pathway dependence, what differs is when that dependence occurs. In education sector, a durable divide opens up almost immediately, a conflict that starts with Disapproval is on a faster track to protest than one starting with Demand, Reject, or Threaten, and that gap holds from early on. Health-sector conflicts, by contrast, behave as though starting event simply doesn't matter for most of their lifespan, its effect only shows up among the small number of disputes that drag on for years. In short, education's escalation is decided early, by which stage a conflict starts at; health's is decided late, by how long it lasts.

This brings the three analyses together. Subsection A (Escalation trajectory) showed that education sector conflicts tend to skip the threat stage on the way to protest, while health sector conflicts more often pass through it. Subsection B (Temporal analysis) showed that health sector sequences take longer to complete than equivalent education sector sequences, with the gap widening rather than narrowing as sequences grow longer. Subsection D (Survival Analysis: Time to Protest) points to a possible link between the two: in education sector, disapproval acts as a early trigger that produces fast, direct pathways bypassing intermediate stages and reaches protest, visibly separating from the rest within months. In health sector, escalation instead proceeds as a slow process in which the stage at which it began matters little for most of the conflict's lifespan. This suggests institutions could tailor their response to each sector's logic, watching for early signs of disapproval in education disputes, and staying engaged over time in health disputes, while affected groups on both sides might use this same distinction to better judge when and how to coordinate their own response.

\FloatBarrier
\section{Conclusion \& Future Work}

This paper set out to understand whether social unrest escalation follows a discernible structure, and if so, whether that structure varies across institutional settings. Using GDELT event sequences from 2015 to 2022, we traced escalation across two domains through three complementary analyses: the distribution of escalation pathway types, the time required to move between stages, and the degree to which a conflict's starting point shapes its subsequent trajectory to reach a protest.

Taken together, these three analyses give a consistent picture. Escalation is path-dependent, not a uniform climb toward protest. How a conflict unfolds depends on where it starts, how directly it moves through the ladder, and how long it has already run. The two domains look quite different here. Education-sector conflicts escalate early and sharply once they open with Disapproval, while health-sector conflicts escalate slowly and diffusely, with the starting point barely mattering until a dispute has dragged on for years. The path to protest has structure, and that structure depends on the sector.

These findings carry practical implications beyond their empirical interest. If escalation follows a structured, path-dependent process, then the conditions under which early-stage grievances are more or less likely to reach protest become, in principle, identifiable early. For institutions and policymakers operating in sectors prone to collective unrest, this matters: a conflict group that opens with public disapproval in an education setting is, on the evidence here, on a measurably faster track to protest than one opening with a demand or rejection, and that difference is visible within months rather than years. Health-sector institutions face a different dynamic; the signal is weaker and slower to emerge, suggesting that grievances in that sector tend to develop more gradually. More broadly, the approach demonstrated here may help researchers, civil society organizations, and those with an interest in understanding how disputes develop and what drives them, providing a clearer empirical picture of the stages through which collective grievances pass on their way to open action.

Future work could extend the analysis to additional sectors such as labour disputes, environmental conflicts, or electoral unrest, to test whether the patterns we observe here are a general feature of how civil unrest escalates or something specific to these two domains. Replicating the analysis on a conflict event dataset other than GDELT, would help establish whether the structural patterns we identify reflect genuine conflict dynamics or are shaped by the particular characteristics of this data source. Incorporating direct measures of institutional context would strengthen the understanding and findings of the work.

\section*{Acknowledgements}

We would like to thank the TDI-LAB, University of Leeds, for providing computational resources that supported the large-scale data processing, and the GDELT project for the valuable data on the social unrest event. This work is supported by a UKRI Future Leaders Fellowship (UKRI3495): ``\emph{Smart City Commons of Trustworthy Distributed Intelligence - ARTIO 2.0}''.

\bibliography{bibliography}

@article{willis2021covid,
  title={"Covid Just Amplified the Cracks of the System": Working as a Frontline Health Worker during the COVID-19 Pandemic},
  author={Willis, Karen and Ezer, Paul and Lewis, Sophie and Bismark, Marie and Smallwood, Natasha},
  journal={International Journal of Environmental Research and Public Health},
  volume={18},
  number={19},
  pages={10178},
  year={2021},
  publisher={MDPI},
  doi={10.3390/ijerph181910178}
}

@article{goudarzi2023sudden,
  title={The sudden transition to online learning: Teachers' experiences of teaching during the COVID-19 pandemic},
  author={Goudarzi, Elahe and Hasanvand, Sahar and Raoufi, Somayeh and Amini, Mahnaz},
  journal={PLOS ONE},
  volume={18},
  number={11},
  pages={e0287520},
  year={2023},
  publisher={Public Library of Science},
  doi={10.1371/journal.pone.0287520}
}

@article{irimu2018tackling,
title={Tackling health professionals' strikes: An essential part of health system strengthening in Kenya},
author={Irimu, Grace and Ogero, Morris and Mbevi, George and Kariuki, Carolyne and Gathara, David and Akech, Samuel and Barasa, Edwine and Tsofa, Benjamin and English, Mike},
journal={BMJ Global Health},
volume={3},
number={6},
pages={e001136},
year={2018},
publisher={BMJ Publishing Group},
doi={10.1136/bmjgh-2018-001136}
}

@article {Lyon0722-12437R2,
	author = {Lyon, Melissa Arnold and Kraft, Matthew A.},
	title = {Teacher Strikes as Public Signals},
	elocation-id = {0722-12437R2},
	year = {2024},
	doi = {10.3368/jhr.0722-12437R2},
	publisher = {University of Wisconsin Press},
	issn = {0022-166X},
	URL = {https://jhr.uwpress.org/content/early/2024/04/01/jhr.0722-12437R2},
	eprint = {https://jhr.uwpress.org/content/early/2024/04/01/jhr.0722-12437R2.full.pdf},
	journal = {Journal of Human Resources}
}

@inproceedings{schrodt2008cameo,
  title={The CAMEO (conflict and mediation event observations) actor coding framework},
  author={Schrodt, Philip A and Yilmaz, Om{\"u}r and Gerner, Deborah J and Hermreck, Dennis},
  booktitle={2008 Annual Meeting of the International Studies Association},
  year={2008}
}

@article{qiao2017predicting,
  title={Predicting social unrest events with hidden Markov models using GDELT},
  author={Qiao, Fengcai and Li, Pei and Zhang, Xin and Ding, Zhaoyun and Cheng, Jiajun and Wang, Hui and others},
  journal={Discrete Dynamics in Nature and Society},
  volume={2017},
  year={2017},
  publisher={Hindawi}
}

@inproceedings{galla2018predicting,
  title={Predicting social unrest using GDELT},
  author={Galla, Divyanshi and Burke, James},
  booktitle={Machine Learning and Data Mining in Pattern Recognition: 14th International Conference, MLDM 2018, New York, NY, USA, July 15-19, 2018, Proceedings, Part II 14},
  pages={103--116},
  year={2018},
  organization={Springer}
}

@book{Tilly1978,
    author = {Charles Tilly},
    title = {From Mobilization to Revolution},
    year = {1978},
    publisher = {Addison-Wesley},
    address = {Reading, MA}
}

@book{McAdam1982,
    author = {Doug McAdam},
    title = {Political Process and the Development of Black Insurgency, 1930-1970},
    year = {1982},
    publisher = {University of Chicago Press},
    address = {Chicago}
}

@book{Tarrow1994,
    author = {Sidney Tarrow},
    title = {Power in Movement: Social Movements and Contentious Politics},
    year = {1994},
    publisher = {Cambridge University Press},
    address = {Cambridge}
}

@book{PivenCloward1977,
    author = {Frances Fox Piven and Richard A. Cloward},
    title = {Poor People's Movements: Why They Succeed, How They Fail},
    year = {1977},
    publisher = {Pantheon Books},
    address = {New York}
}

@book{Gamson1982,
    author = {William A. Gamson and Bruce Fireman and Steven Rytina},
    title = {Encounters with Unjust Authority},
    year = {1982},
    publisher = {Dorsey Press},
    address = {Homewood, IL}
}

@book{MorrisMueller1992,
    editor = {Aldon D. Morris and Carol McClurg Mueller},
    title = {Frontiers in Social Movement Theory},
    year = {1992},
    publisher = {Yale University Press},
    address = {New Haven, CT}
}

@book{JohnstonKlandermans1995,
    editor = {Hank Johnston and Bert Klandermans},
    title = {Social Movements and Culture},
    year = {1995},
    publisher = {University of Minnesota Press},
    address = {Minneapolis, MN},
    series = {Social Movements, Protest, and Contention},
    volume = {4}
}

@article{zhao2021event,
  title={Event prediction in the big data era: A systematic survey},
  author={Zhao, Liang},
  journal={ACM Computing Surveys (CSUR)},
  volume={54},
  number={5},
  pages={1--37},
  year={2021},
  publisher={ACM New York, NY, USA}
}

@book{scott2023ideology,
  title={Ideology and the new social movements},
  author={Scott, Alan},
  year={2023},
  publisher={Routledge}
}

@incollection{kriesi1996organizational,
  title={The Organizational Structure of New Social Movements in a Political Context},
  author={Kriesi, Hanspeter},
  booktitle={Comparative Perspectives on Social Movements},
  editor={McAdam, Doug and McCarthy, John D. and Zald, Mayer N.},
  pages={152--184},
  year={1996},
  publisher={Cambridge University Press},
  address={Cambridge, UK},
}

@book{tarrow1998power,
  title={Power in Movement: Social Movements and Contentious Politics},
  author={Tarrow, Sidney G.},
  edition={2nd},
  year={1998},
  publisher={Cambridge University Press},
  address={Cambridge, UK},
}

@article{williams2004cultural,
  title={The cultural contexts of collective action: Constraints, opportunities, and the symbolic life of social movements},
  author={Williams, Rhys H},
  journal={The Blackwell companion to social movements},
  pages={91--115},
  year={2004},
  publisher={Wiley Online Library}
}

@article{andretta2016participants,
  title={Participants in trade union-staged demonstrations: a cross-country comparison},
  author={Andretta, Massimiliano and Bosi, Lorenzo and Porta, Donatella della},
  journal={Transfer: European Review of Labour and Research},
  volume={22},
  number={3},
  pages={295--313},
  year={2016},
  publisher={SAGE Publications Sage UK: London, England}
}

@article{mccarthy1977resource,
  title={Resource mobilization and social movements: A partial theory},
  author={McCarthy, John D. and Zald, Mayer N.},
  journal={American Journal of Sociology},
  volume={82},
  number={6},
  pages={1212--1241},
  year={1977},
  publisher={University of Chicago Press}
}

@article{snow1988ideology,
  title={Ideology, Frame Resonance, and Participant Mobilization},
  author={Snow, David A. and Benford, Robert D.},
  journal={International Social Movement Research},
  volume={1},
  pages={197--217},
  year={1988}
}

@article{liu2024war,
  title={The War of Ideas: Institutions and Global Media Bias},
  author={Liu, Sibo and Makarin, Alexey and Wu, Jinfeng and Zhang, Dong},
  journal={Available at SSRN 4785567},
  year={2024}
}

@inproceedings{leetaru2013gdelt,
  author    = {Kalev Leetaru and Philip A. Schrodt},
  title     = {GDELT: Global Data on Events, Location, and Tone, 1979--2012},
  booktitle = {Proceedings of the International Studies Association (ISA) Annual Convention},
  address   = {San Francisco, CA, USA},
  month     = apr,
  year      = {2013},
  note      = {Version 1.0},
  url       = {http://data.gdeltproject.org/documentation/ISA.2013.GDELT.pdf}
}

@article{mccombs1972agenda,
  title={The agenda-setting function of mass media},
  author={McCombs, Maxwell E. and Shaw, Donald L.},
  journal={Public Opinion Quarterly},
  volume={36},
  number={2},
  pages={176--187},
  year={1972},
  publisher={Oxford University Press}
}

@article{ward2013comparing,
  title={Comparing GDELT and ICEWS Event Data},
  author={Ward, Michael D. and Beger, Andreas and Cutler, Joshua and Dickenson, Matthew and Dorff, Cassy L. and Radford, Ben},
  journal={Analysis},
  volume={21},
  number={4},
  pages={267--297},
  year={2013},
  publisher={Cambridge University Press}
}

@article{boschee2015icews,
  title={ICEWS coded event data},
  author={Boschee, Elizabeth and Lautenschlager, Jennifer and O'Brien, Sean and Shellman, Steve and Starz, James and Ward, Michael},
  journal={Data in Brief},
  volume={2},
  pages={57--61},
  year={2015},
  publisher={Elsevier}
}

@book{chenoweth2011why,
  title={Why Civil Resistance Works: The Strategic Logic of Nonviolent Conflict},
  author={Chenoweth, Erica and Stephan, Maria J.},
  year={2011},
  publisher={Columbia University Press},
  address={New York, NY}
}

@inproceedings{keertipati2014multi,
  title={Multi-level analysis of peace and conflict data in GDELT},
  author={Keertipati, Swetha and Savarimuthu, Bastin Tony Roy and Purvis, Maryam and Purvis, Martin},
  booktitle={Proceedings of the MLSDA 2014 2nd Workshop on Machine Learning for Sensory Data Analysis},
  pages={33--40},
  year={2014}
}

@article{wall1995conflict,
  title={Conflict and its management},
  author={Wall, James A. and Callister, Ronda Roberts},
  journal={Journal of Management},
  volume={21},
  number={3},
  pages={515--558},
  year={1995},
  publisher={SAGE Publications}
}

@book{clark2014handbook,
  title={Handbook for Nonviolent Campaigns},
  author={Clark, Howard and Gárate, Javier and Sheehan, Joanne and Wilsnack, Dorie},
  year={2014},
  edition={2},
  publisher={War Resisters' International},
  note={Discusses stages of escalation in nonviolent campaigns and strategies for effective nonviolent action.}
}

@manual{CAMEO2012,
  title        = {CAMEO: Conflict and Mediation Event Observations Event and Actor Codebook},
  author       = {Philip A. Schrodt},
  organization = {Event Data Project, Department of Political Science, Pennsylvania State University},
  address      = {University Park, PA},
  year         = {2012},
  note         = {Version 1.1b3. Major contributors include Deborah J. Gerner, Ömür Yilmaz, Dennis Hermrick, Baris Kesgin, Peter Picucci, Joseph Pull, Almas Sayeed, Sarah Stacey, Matthias Heilke, Jay Yonamine, and Benjamin Bagozzi.},
  url          = {http://eventdata.psu.edu/},
}

@article{Craveiro2024IndustrialActions,
  author  = {Craveiro, Isabel and Choudhury, Prasanta Kumar and de Oliveira, Ana Paula C. and Pereira, Ana and Fronteira, Ines and Chança, Rosa and Cometto, Giorgio and Dal Poz, Mario R. and Ferrinho, Paulo},
  title   = {Impacts of industrial actions, protests, strikes and lockouts by health and care workers during COVID-19 and other pandemic contexts: a systematic review},
  journal = {Human Resources for Health},
  year    = {2024},
  volume  = {22},
  number  = {1},
  pages   = {47},
  doi     = {10.1186/s12960-024-00923-y},
  url     = {https://doi.org/10.1186/s12960-024-00923-y},
  pmid    = {38956631},
  pmcid   = {PMC11221126}
}

@article{sari2025social,
  author  = {Sari, Enes},
  title   = {Social unrest in transition: examining civic participation and political polarization before and during COVID-19},
  journal = {Cogent Social Sciences},
  volume  = {11},
  number  = {1},
  pages   = {2599575},
  year    = {2025},
  doi     = {10.1080/23311886.2025.2599575},
  publisher = {Informa UK Limited}
}

@article{stuart2023labor,
  author    = {Stuart, Mark and Trappmann, Vera and Bessa, Ioulia and Joyce, Simon and Neumann, Denis and Umney, Charles},
  title     = {Labor unrest and the future of work: global struggles against food delivery platforms},
  journal   = {Labor Studies Journal},
  year      = {2023},
  volume    = {48},
  number    = {2},
  pages     = {149--173},
  doi       = {10.1177/0160449X231178780},
  publisher = {SAGE Publications}
}

@article{fang2024bias,
  author    = {Fang, Xiao and Che, Shangkun and Mao, Minjia and Zhang, Hongzhe and Zhao, Ming and Zhao, Xiaohang},
  title     = {Bias of AI-generated content: an examination of news produced by large language models},
  journal   = {Scientific Reports},
  volume    = {14},
  pages     = {5224},
  year      = {2024},
  doi       = {10.1038/s41598-024-55686-2}
}

@inproceedings{ansari2025echoes,
  author    = {Ansari, Abolfazl and Zhang, Delvin Ce and 
               Tripto, Nafis Irtiza and Lee, Dongwon},
  title     = {Echoes of Automation: The Increasing Use of 
               {LLMs} in Newsmaking},
  booktitle = {Social, Cultural, and Behavioral Modeling: 
               18th International Conference, {SBP-BRiMS} 2025},
  year      = {2025},
  publisher = {Springer}
}

@book{hallin2004comparing,
  author    = {Hallin, Daniel C. and Mancini, Paolo},
  title     = {Comparing Media Systems: Three Models of Media and Politics},
  publisher = {Cambridge University Press},
  address   = {Cambridge},
  year      = {2004},
  isbn      = {978-0521543088}
}

@article{gruber2023uk,
  author  = {Gruber, Johannes B.},
  title   = {Troublemakers in the Streets? A Framing Analysis of Newspaper Coverage of Protests in the UK 1992--2017},
  journal = {The International Journal of Press/Politics},
  volume  = {28},
  number  = {2},
  pages   = {414--433},
  year    = {2023},
  doi     = {10.1177/19401612221102058}
}

@book{thussu2007news,
  author    = {Thussu, Daya Kishan},
  title     = {News as Entertainment: The Rise of Global Infotainment},
  publisher = {Sage},
  address   = {London},
  year      = {2007},
  isbn      = {978-0-7619-6878-8}
}

@article{weick1976educational,
  author  = {Weick, Karl E.},
  title   = {Educational Organizations as Loosely Coupled Systems},
  journal = {Administrative Science Quarterly},
  volume  = {21},
  number  = {1},
  pages   = {1--19},
  year    = {1976}
}

@book{lipsky1980street,
  author    = {Lipsky, Michael},
  title     = {Street-Level Bureaucracy: Dilemmas of the Individual in Public Services},
  publisher = {Russell Sage Foundation},
  address   = {New York},
  year      = {1980}
}

@book{freidson1970profession,
  author    = {Freidson, Eliot},
  title     = {Profession of Medicine: A Study of the Sociology of Applied Knowledge},
  publisher = {Dodd, Mead \& Company},
  address   = {New York},
  year      = {1970}
}

@misc{ucu2018strikes,
  author       = {{University and College Union}},
  title        = {University Strikes ON After Universities Refuse to Make Further Commitments on Pensions, Pay and Working Conditions},
  year         = {2018},
  howpublished = {\url{https://www.ucu.org.uk/article/12770}},
  note         = {Accessed 2026}
}

@techreport{commonslibrary2016juniordoctors,
  author      = {{House of Commons Library}},
  title       = {Junior Doctor Contracts in England},
  institution = {UK Parliament},
  number      = {CBP-7314},
  year        = {2016},
  url         = {https://commonslibrary.parliament.uk/research-briefings/CBP-7314/}
}

\begin{figure*}[!htbp]
    \centering

     \makebox[\textwidth][c]{Supplementary}
    \par\vspace{0.3cm}
    \begin{subfigure}{0.32\textwidth}
        \centering
        \includegraphics[width=\linewidth]{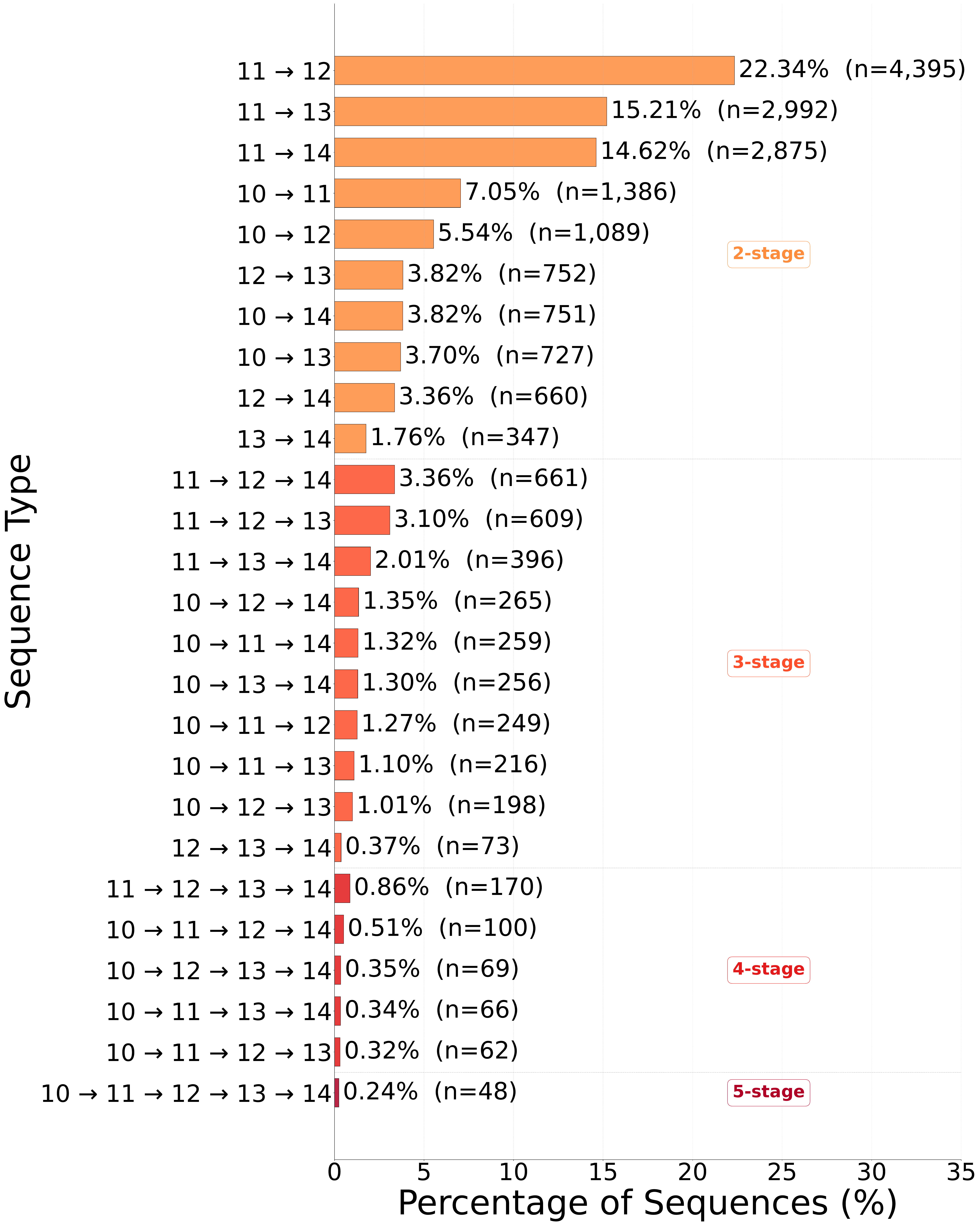}
        \caption{US - EDU sequence distribution}
        \label{fig:timegap_hlh}
    \end{subfigure}
    \hfill
    \begin{subfigure}{0.32\textwidth}
        \centering
        \includegraphics[width=\linewidth]{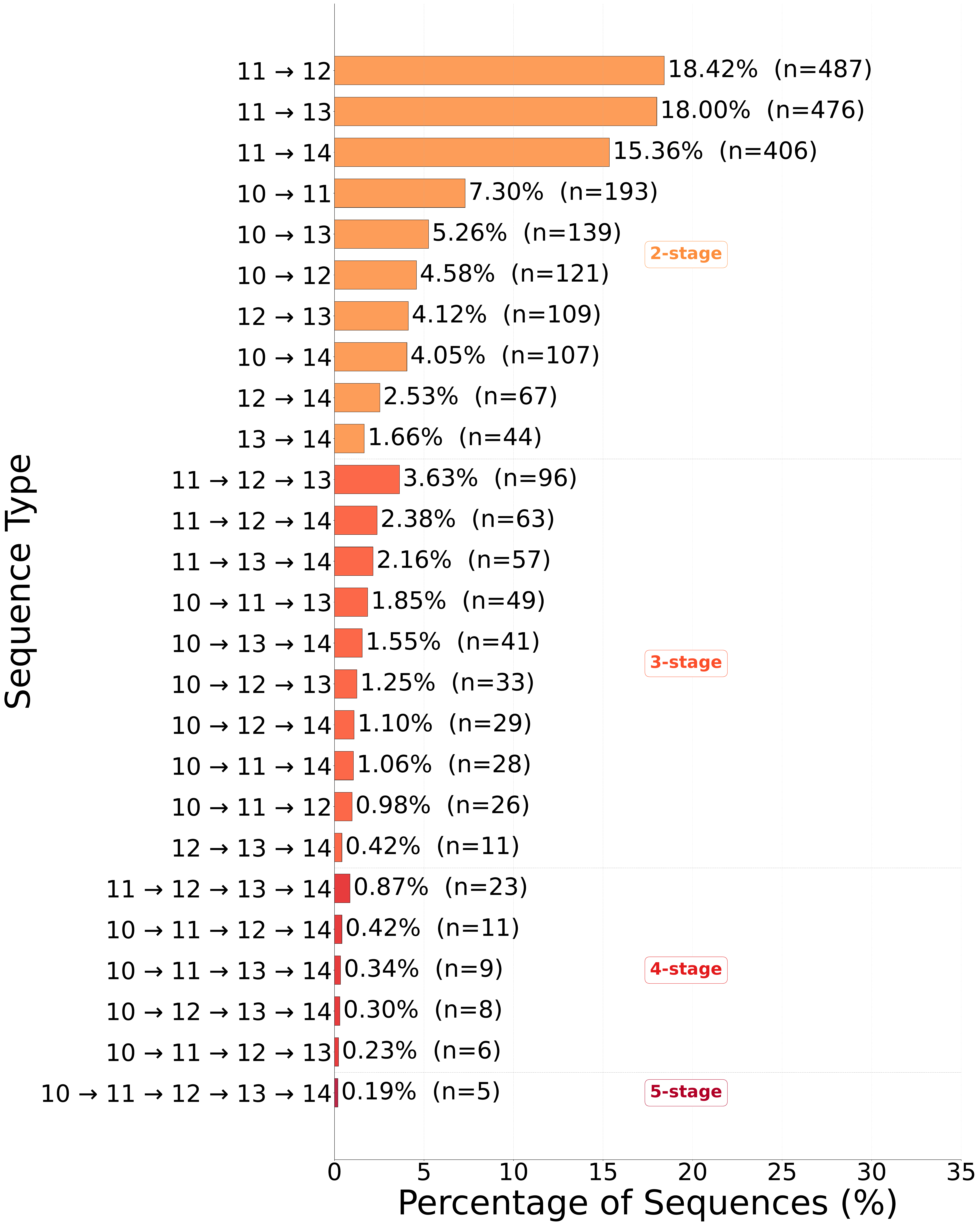}
        \caption{UK - EDU sequence distribution}
        \label{fig:timegap_edu}
    \end{subfigure}
    \hfill
    \begin{subfigure}{0.32\textwidth}
        \centering
        \includegraphics[width=\linewidth]{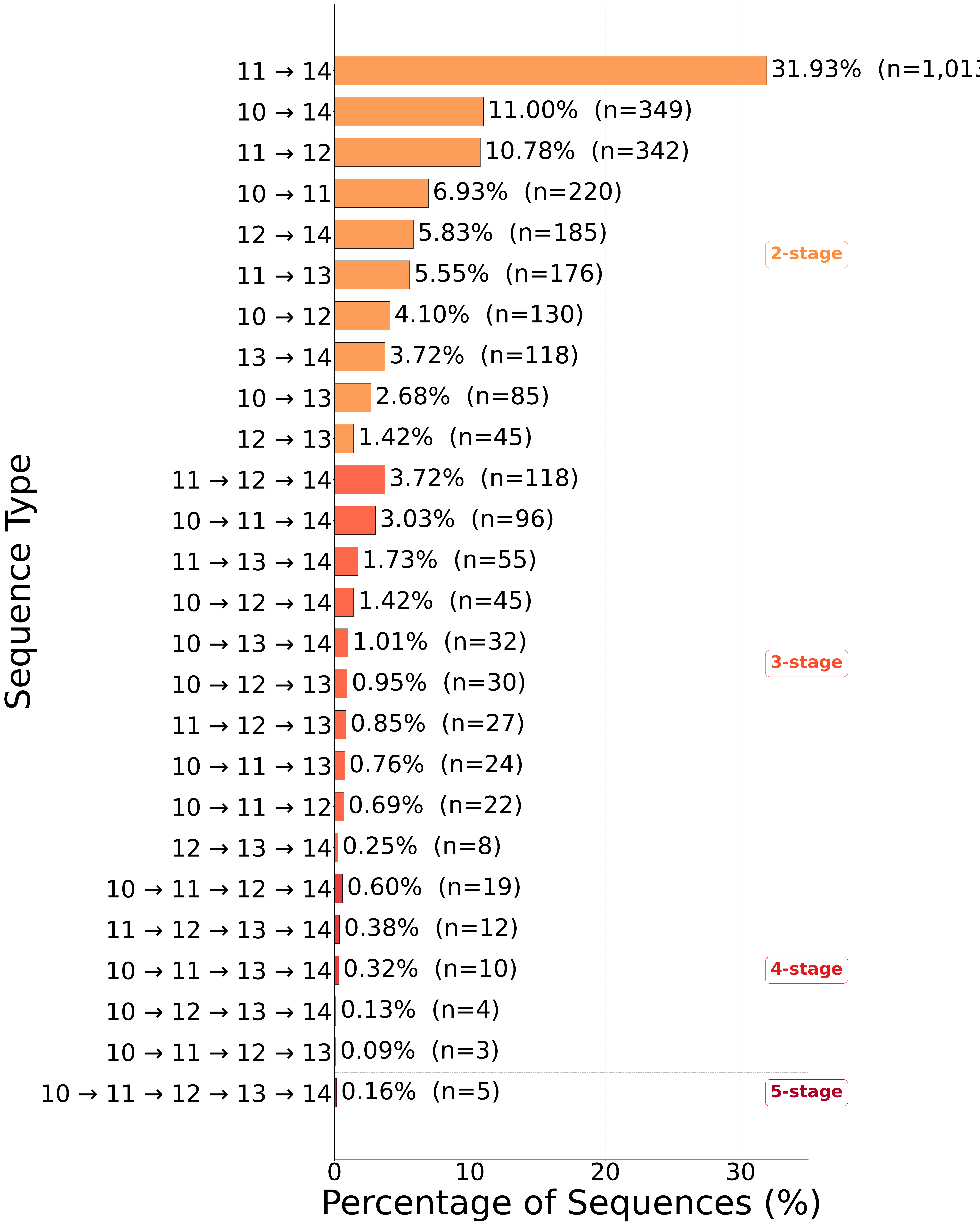}
        \caption{IND - EDU sequence distribution}
        \label{fig:timegap_edu}
    \end{subfigure}

    \vspace{3.5cm}

    \begin{subfigure}{0.3\textwidth}
        \centering
        \includegraphics[width=\textwidth]{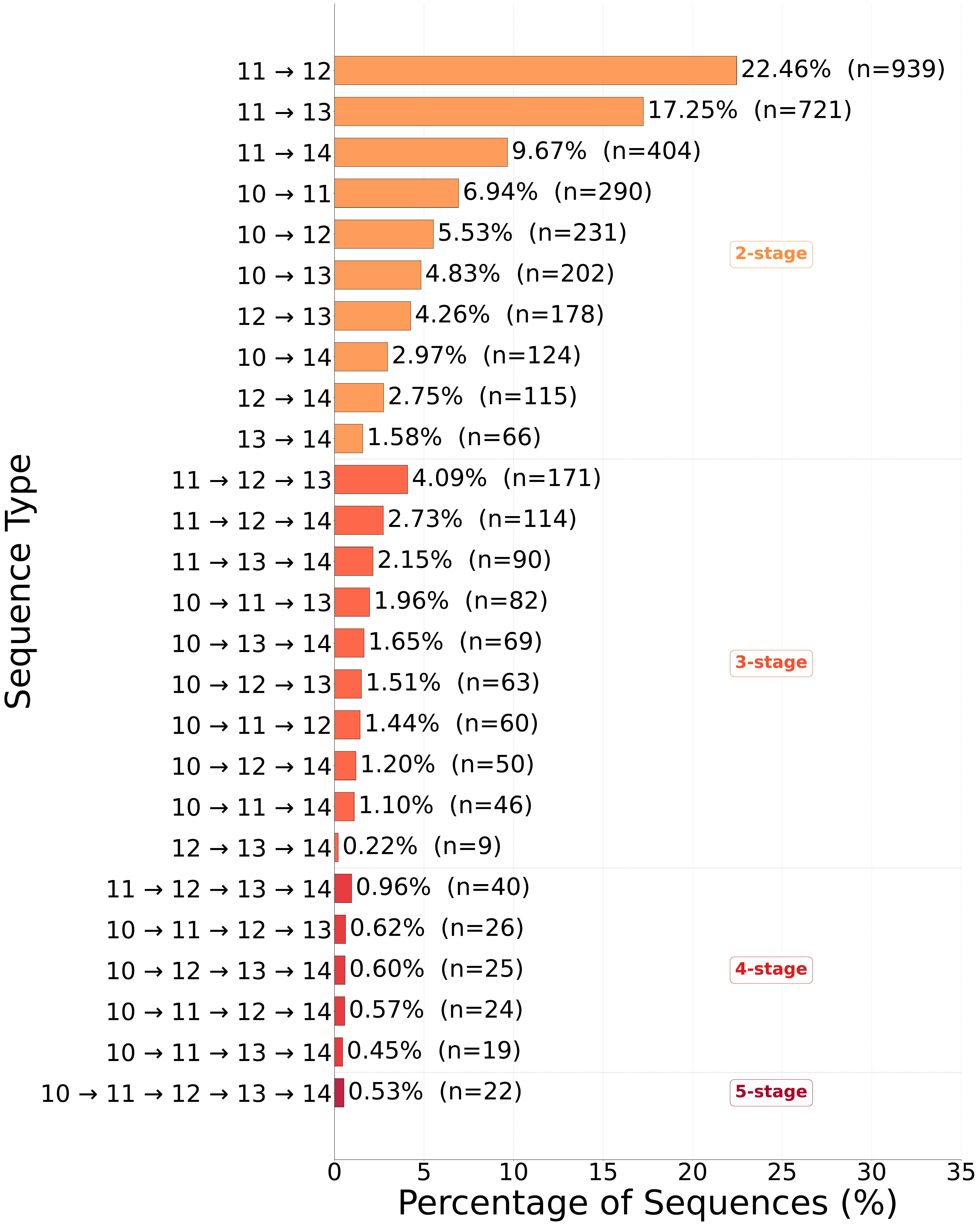}
        \caption{US - HLH sequence distribution}
        \label{fig:timegap_hlh}
    \end{subfigure}
    \hfill
    \begin{subfigure}{0.3\textwidth}
        \centering
        \includegraphics[width=\textwidth]{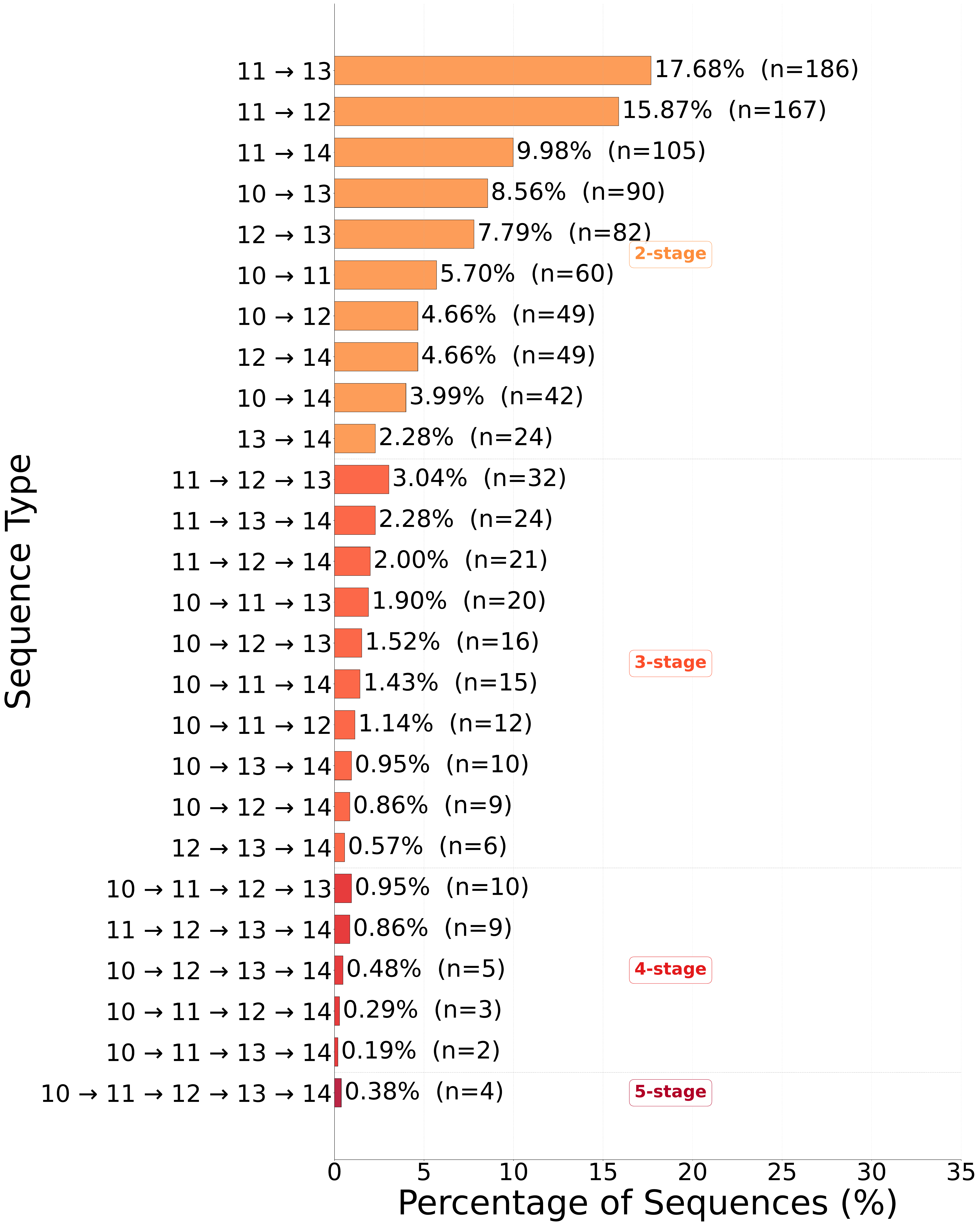}
        \caption{UK - HLH sequence distribution}
        \label{fig:timegap_edu}
    \end{subfigure}
    \hfill
    \begin{subfigure}{0.3\textwidth}
        \centering
        \includegraphics[width=\textwidth]{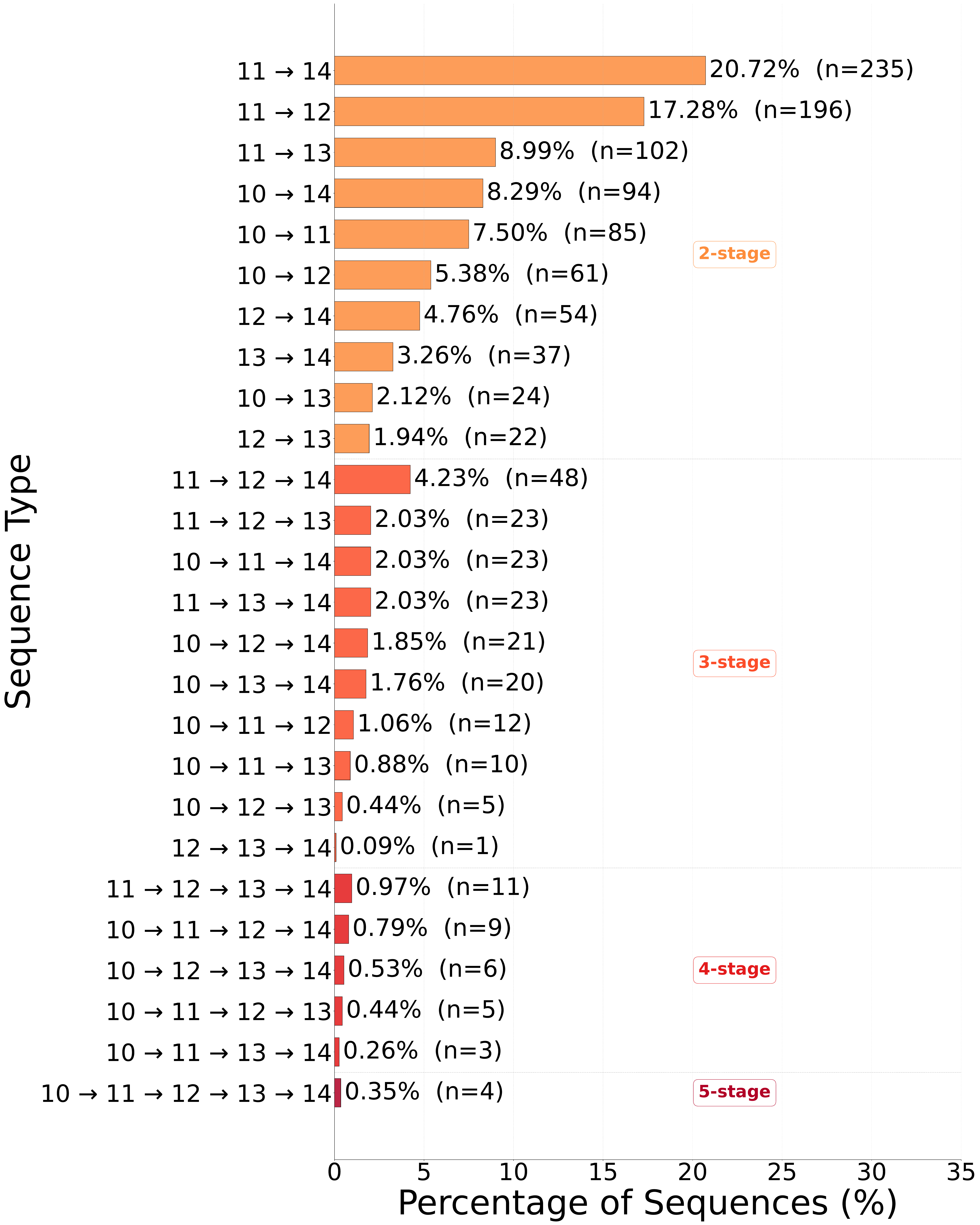}
        \caption{IND - HLH sequence distribution}
        \label{fig:timegap_edu}
    \end{subfigure}

    \caption{Supplementary plots showing the distributions of increasing unrest event sequences for health and education domains country wise.}
    \label{fig:supplementary_plots}
\end{figure*}

\begin{figure*}[!t]
    \centering
    \includegraphics[width=\textwidth]{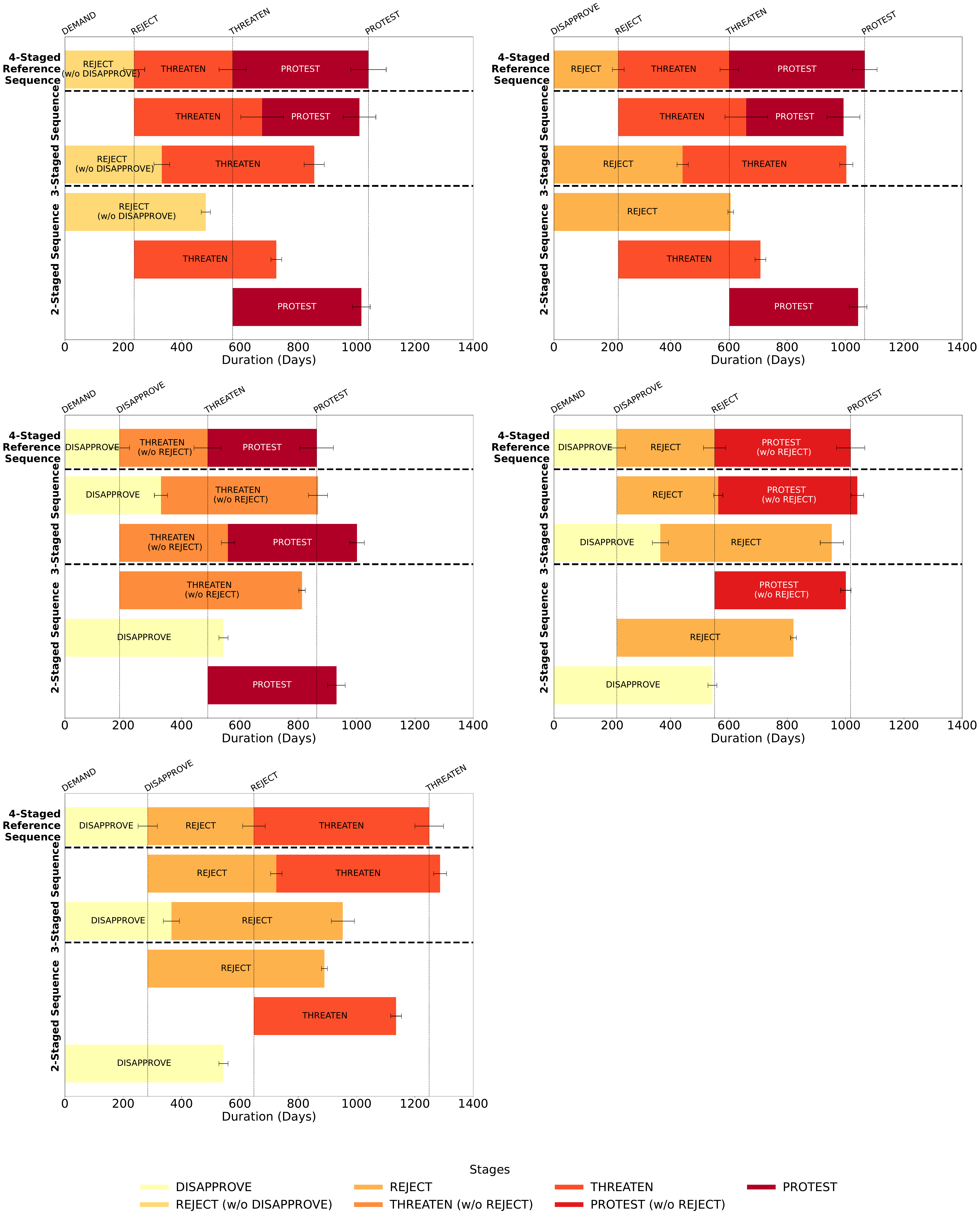}
    \caption{Health unrest events}
    \label{fig:distribution_hlh}
\end{figure*}

\begin{figure*}[!t]
    \centering
    \includegraphics[width=\textwidth]{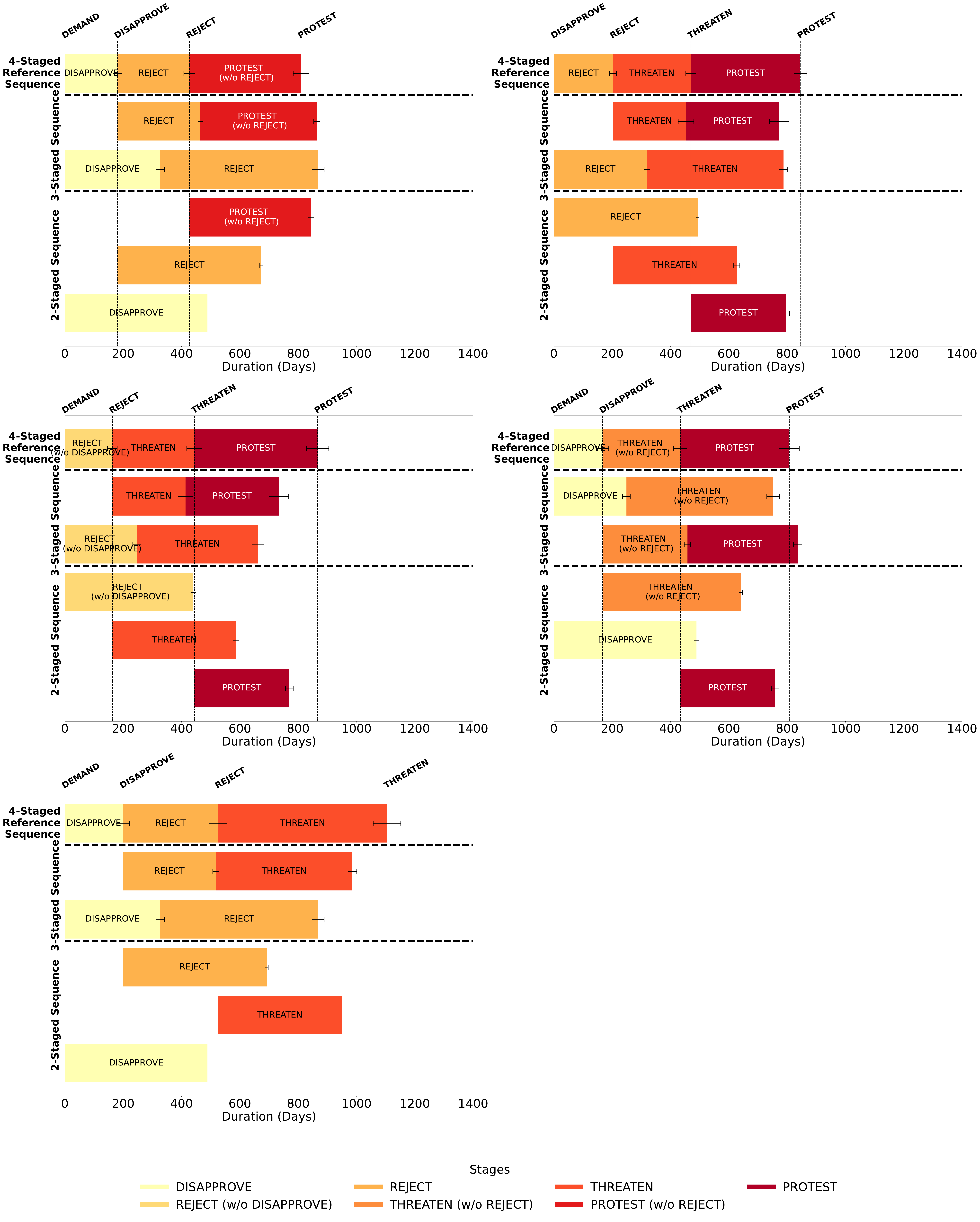}
    \caption{Education unrest events}
    \label{fig:distribution_hlh}
\end{figure*}

\begin{figure*}[p]
    \centering
    \includegraphics[width=\textwidth,height=0.85\textheight,keepaspectratio]{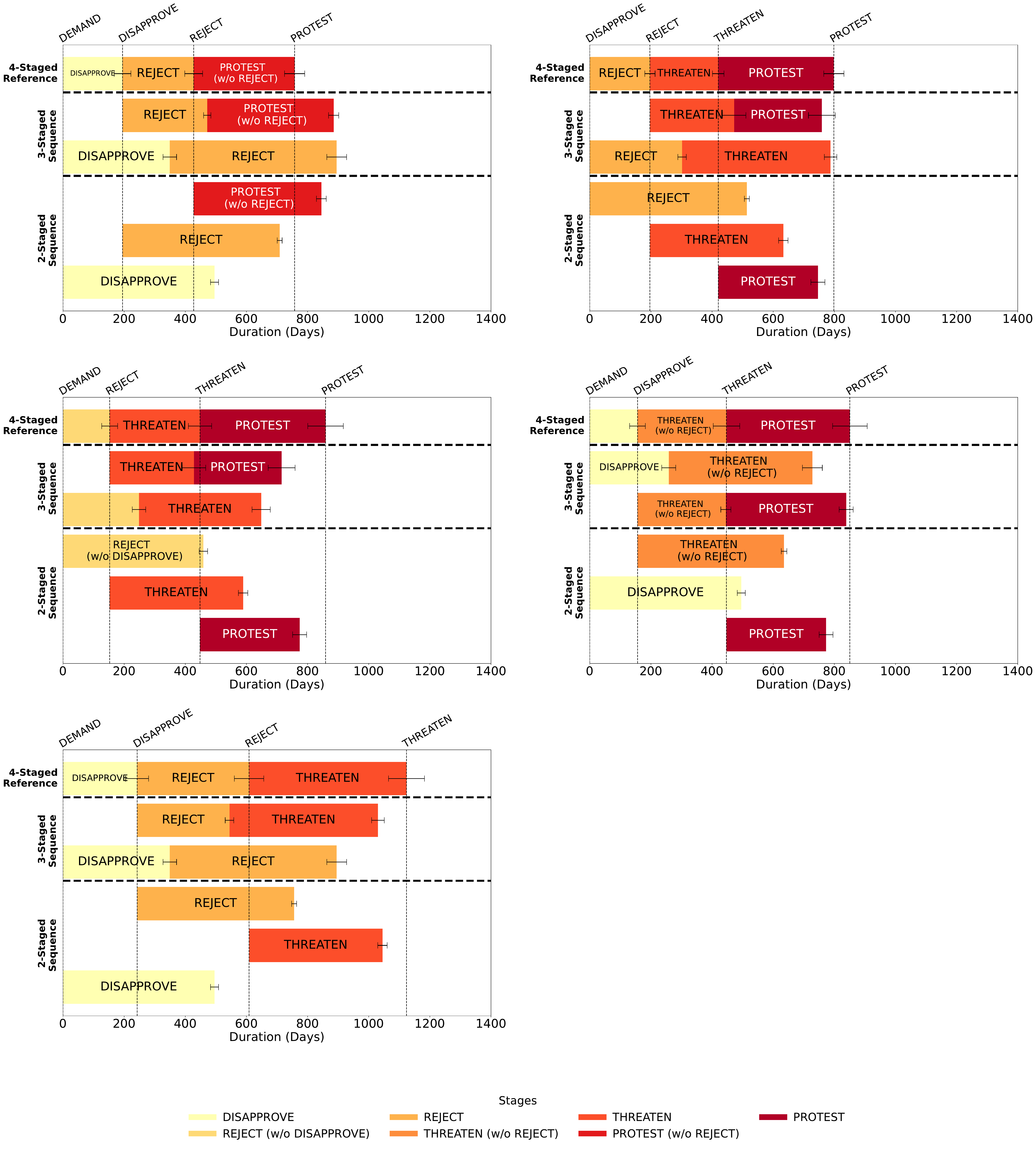}
    \caption{Time taken by event sequences in the education domain, United States.}
    \label{fig:timegap_us_edu}
\end{figure*}

\begin{figure*}[p]
    \centering
    \includegraphics[width=\textwidth,height=0.85\textheight,keepaspectratio]{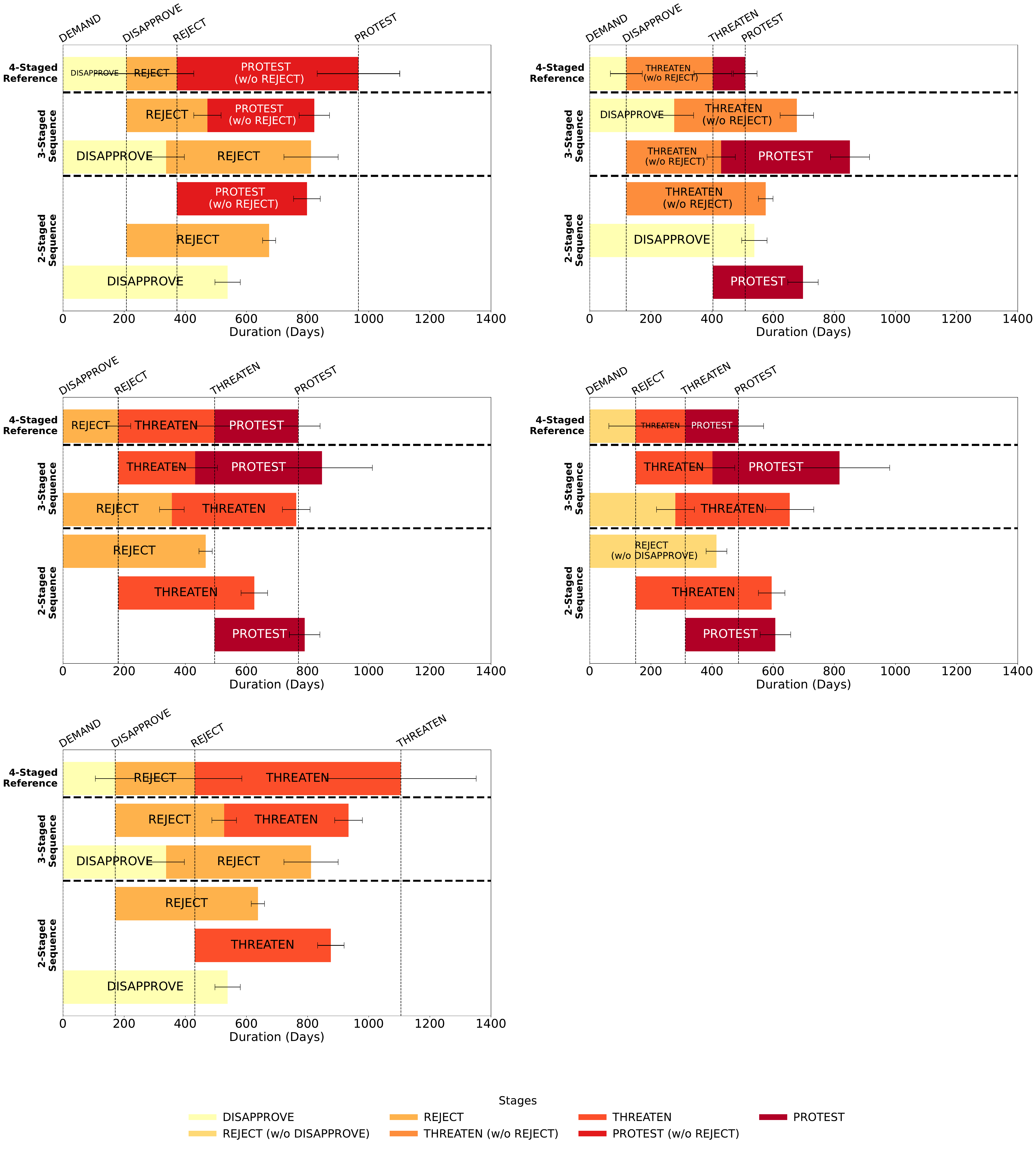}
    \caption{Time taken by event sequences in the education domain, United Kingdom.}
    \label{fig:timegap_uk_edu}
\end{figure*}

\begin{figure*}[p]
    \centering
    \includegraphics[width=\textwidth,height=0.85\textheight,keepaspectratio]{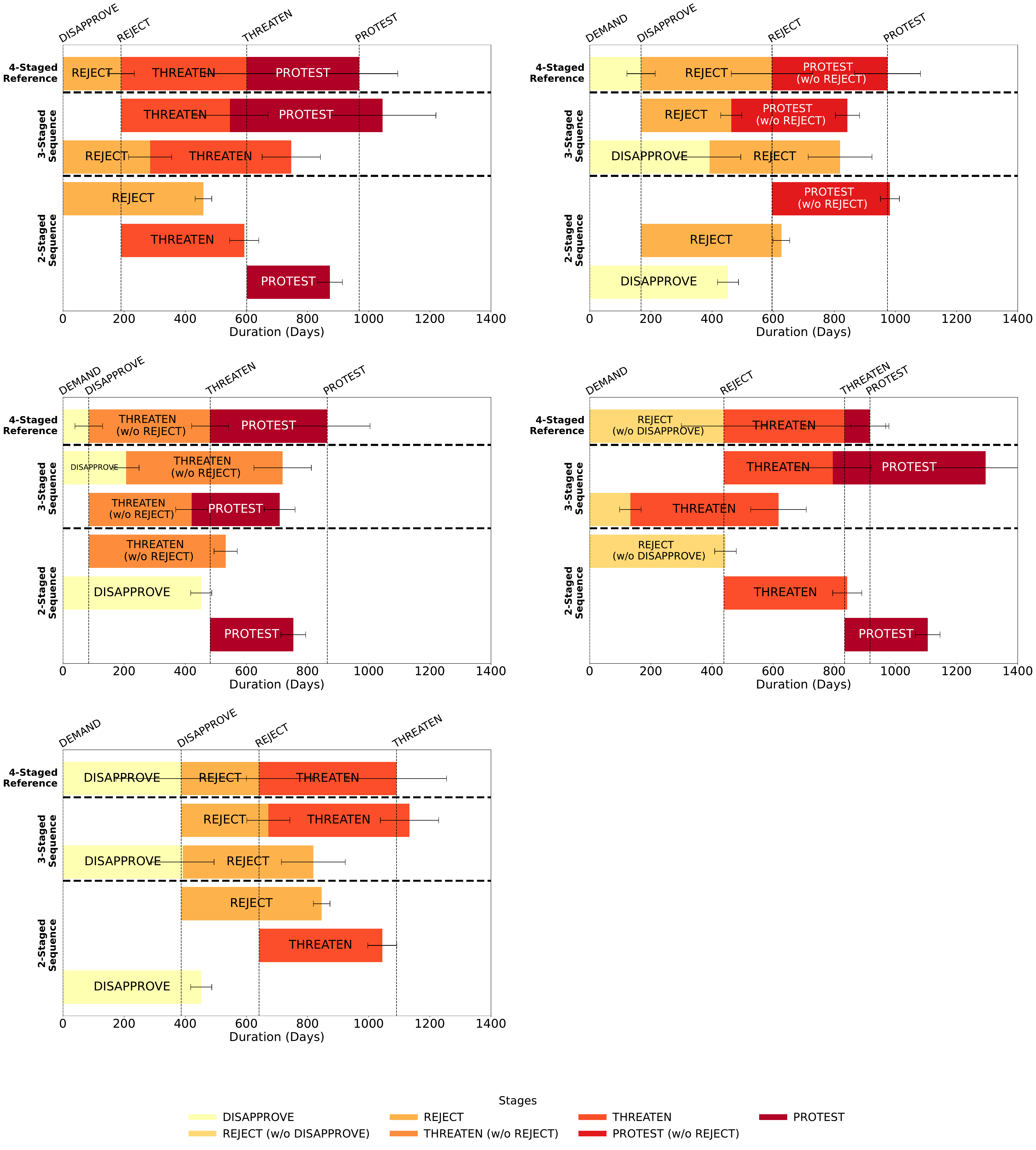}
    \caption{Time taken by event sequences in the education domain, India.}
    \label{fig:timegap_in_edu}
\end{figure*}

\begin{figure*}[p]
    \centering
    \includegraphics[width=\textwidth,height=0.85\textheight,keepaspectratio]{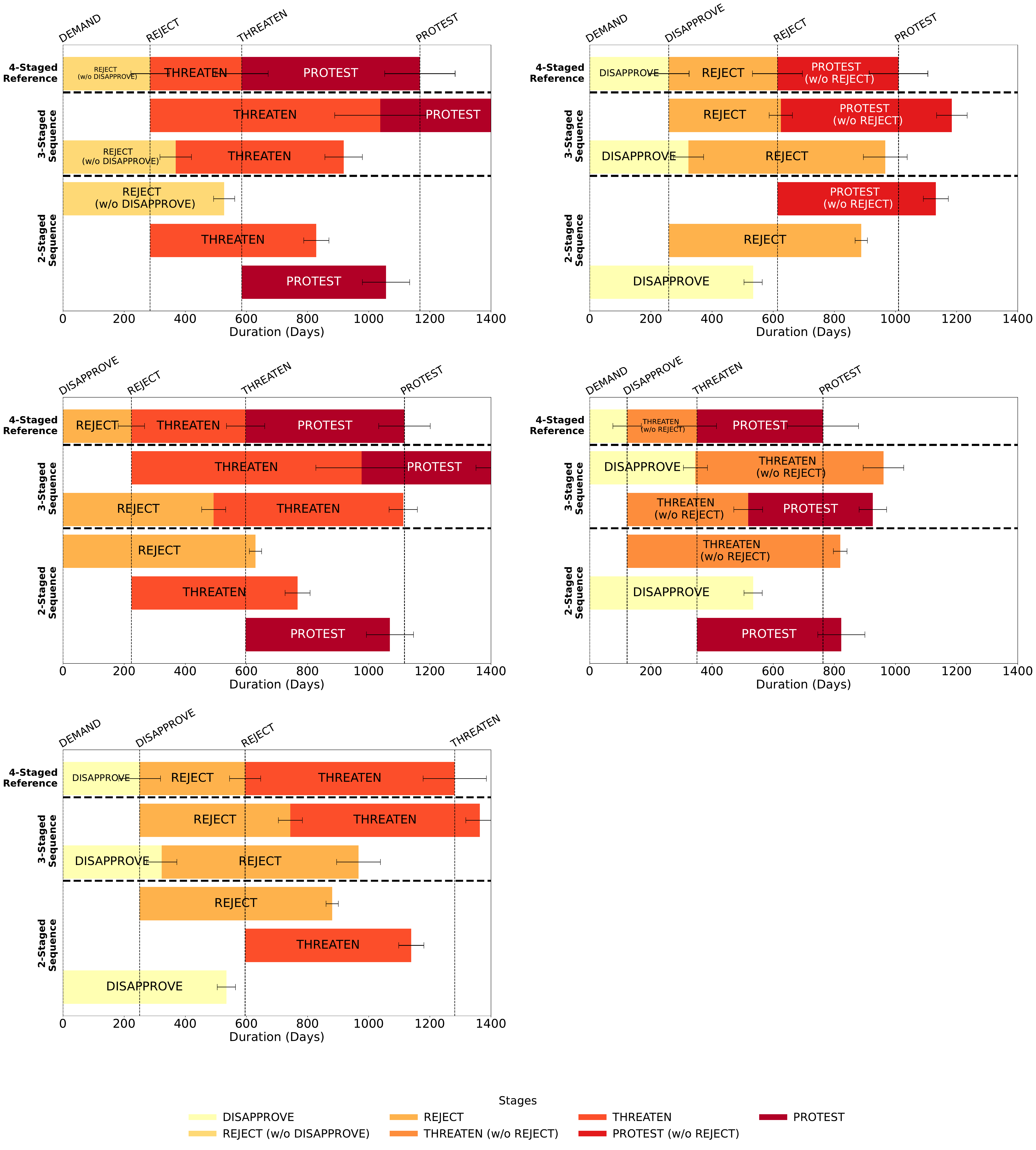}
    \caption{Time taken by event sequences in the health domain, United States.}
    \label{fig:timegap_us_hlh}
\end{figure*}

\begin{figure*}[p]
    \centering
    \includegraphics[width=\textwidth,height=0.85\textheight,keepaspectratio]{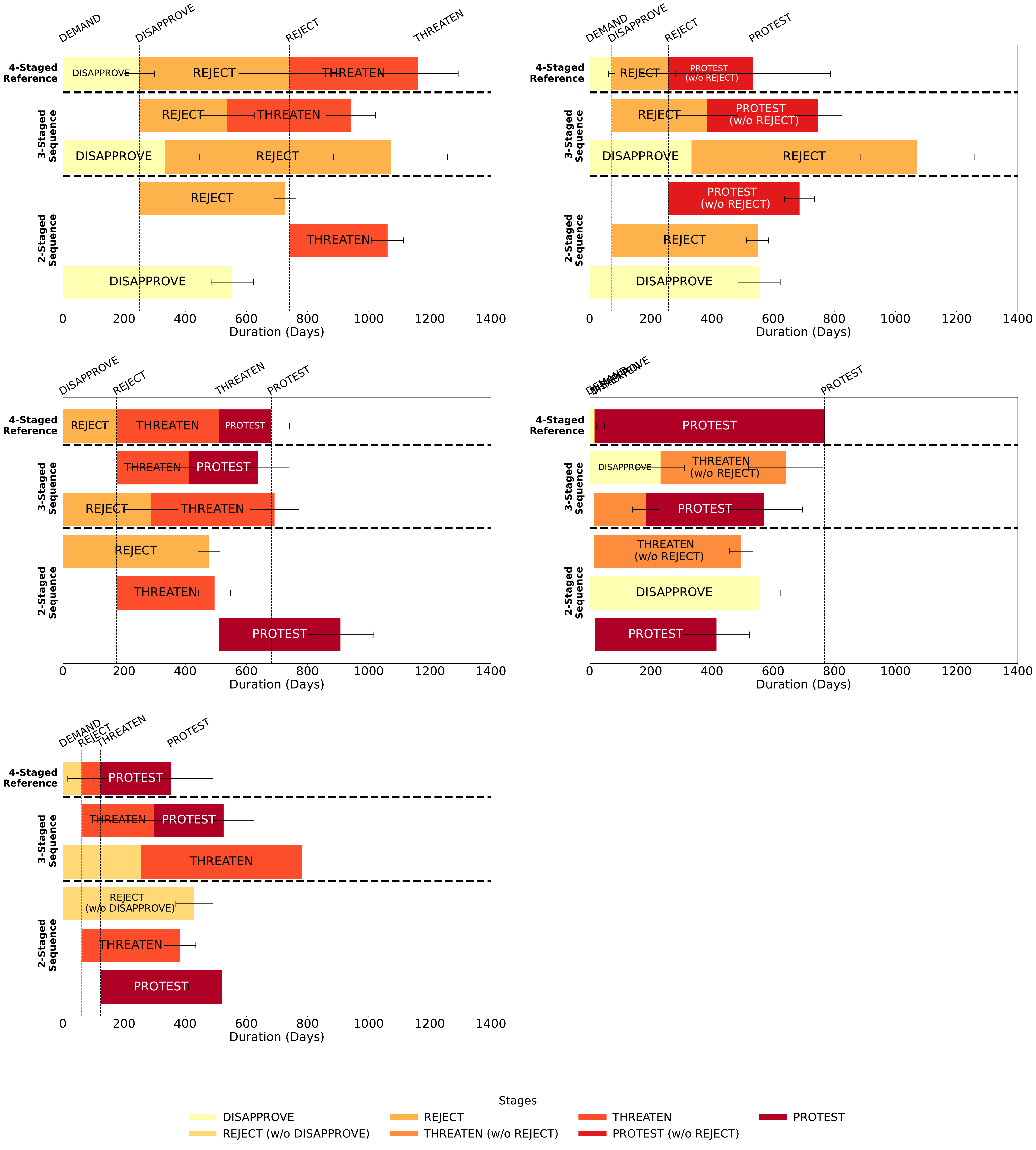}
    \caption{Time taken by event sequences in the health domain, United Kingdom.}
    \label{fig:timegap_uk_hlh}
\end{figure*}

\begin{figure*}[p]
    \centering
    \includegraphics[width=\textwidth,height=0.85\textheight,keepaspectratio]{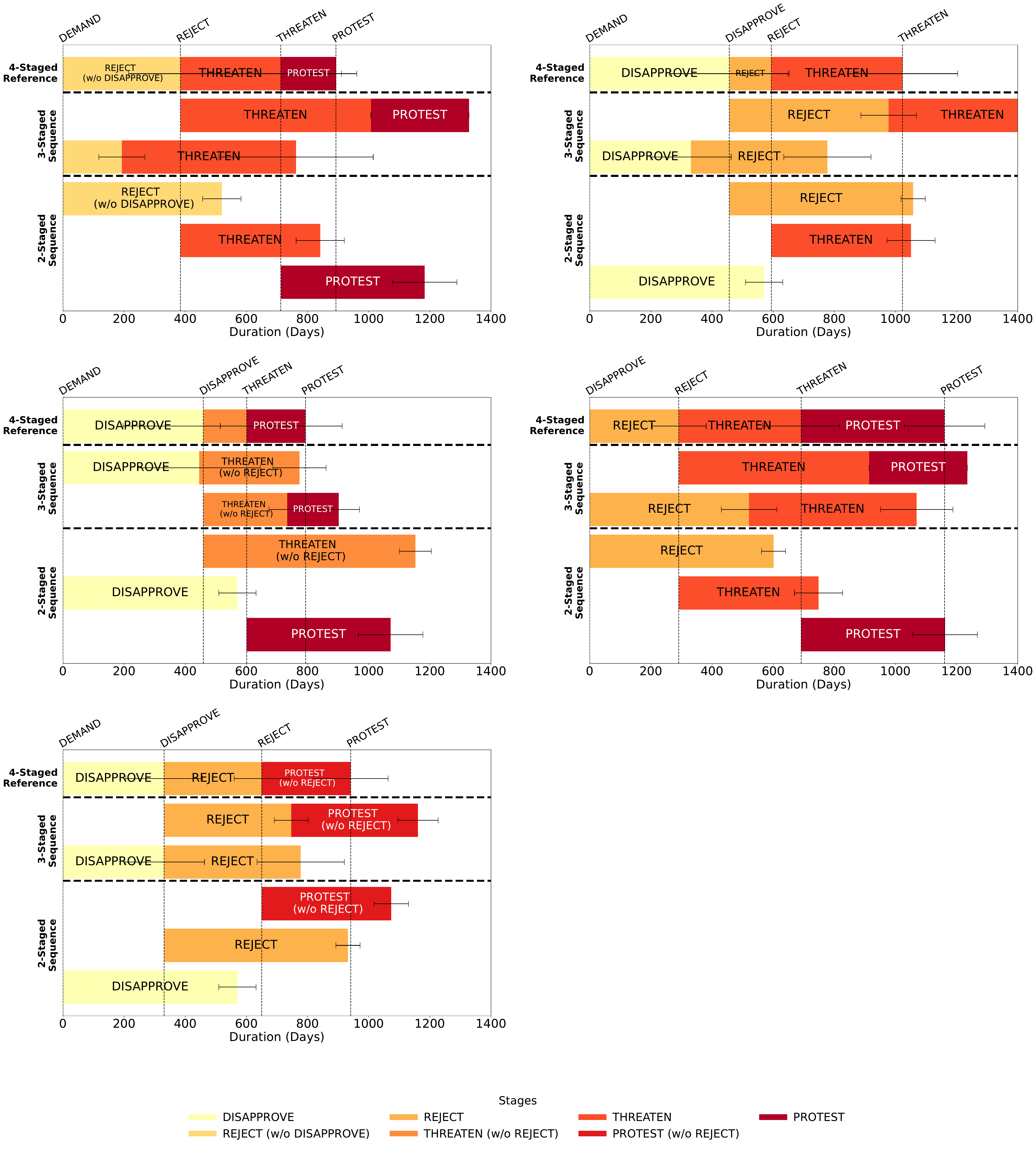}
    \caption{Time taken by event sequences in the health domain, India.}
    \label{fig:timegap_in_hlh}
\end{figure*}

\begin{figure*}[!htbp]
    \centering

    \begin{subfigure}{0.49\textwidth}
        \centering
        \includegraphics[width=\textwidth]{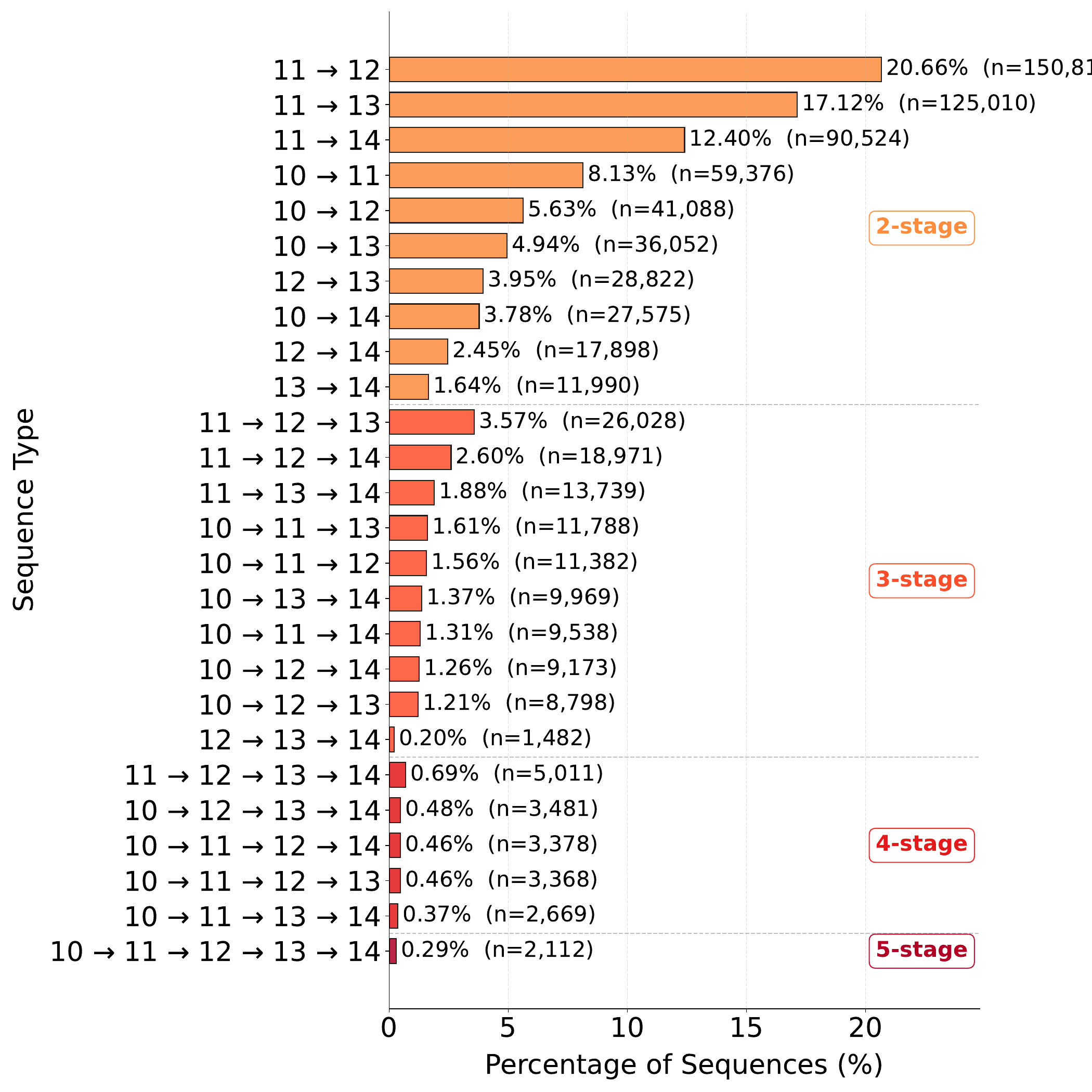}
        \caption{Sequence distribution of Unrest events across all domains}
        \label{fig:timegap_hlh}
    \end{subfigure}
    \hfill
    \begin{subfigure}{0.49\textwidth}
        \centering
        \includegraphics[width=\textwidth]{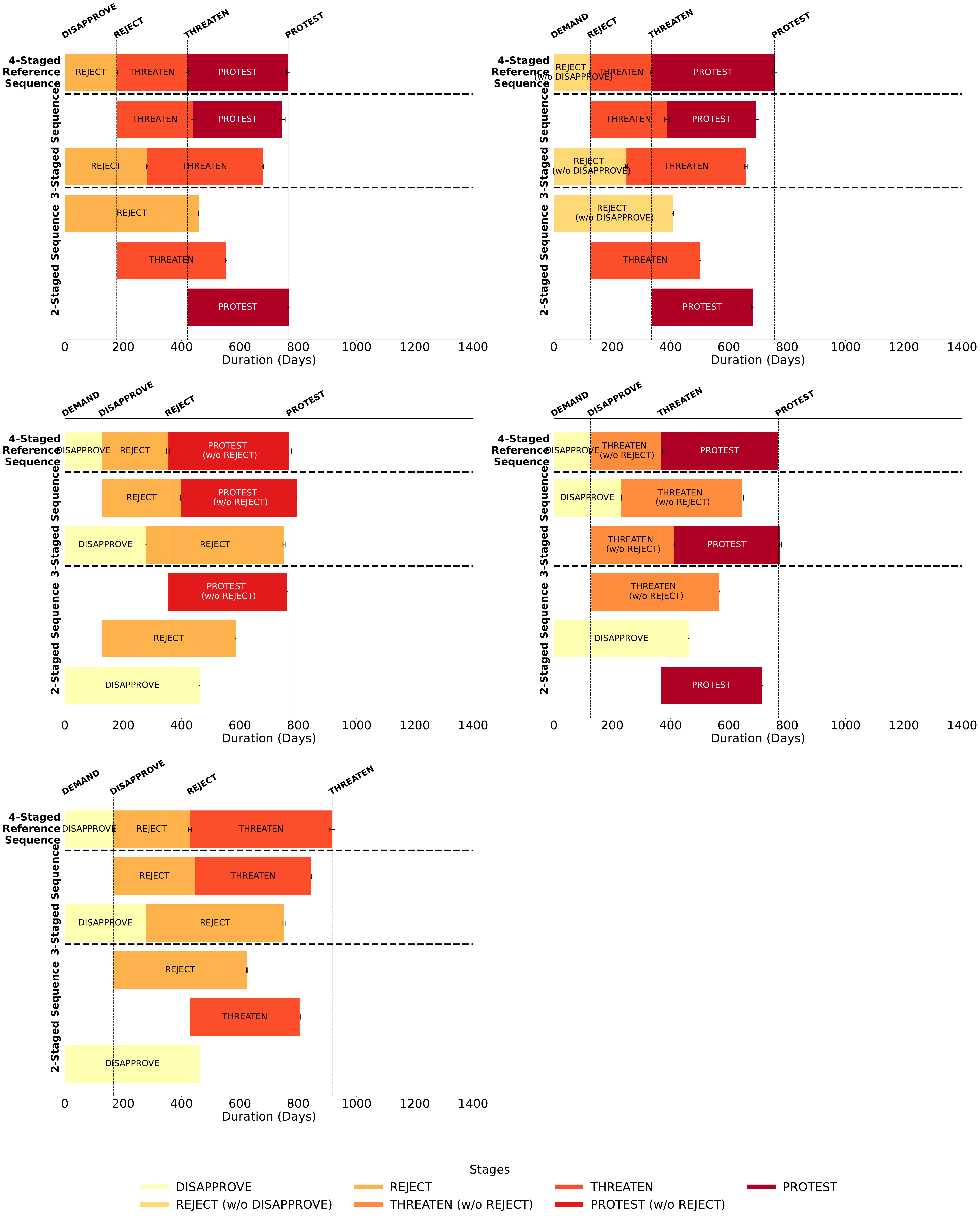}
        \caption{Time taken for unrest events across all domains}
        \label{fig:timegap_edu}
    \end{subfigure}

    \caption{Supplementary plots showing the distribution and time taken by unrest event sequences for all the domains}
    \label{fig:supplementary_plots}
\end{figure*}

\begin{figure*}[!htbp]
    \centering

    \begin{subfigure}{0.49\textwidth}
        \centering
        \includegraphics[width=\textwidth]{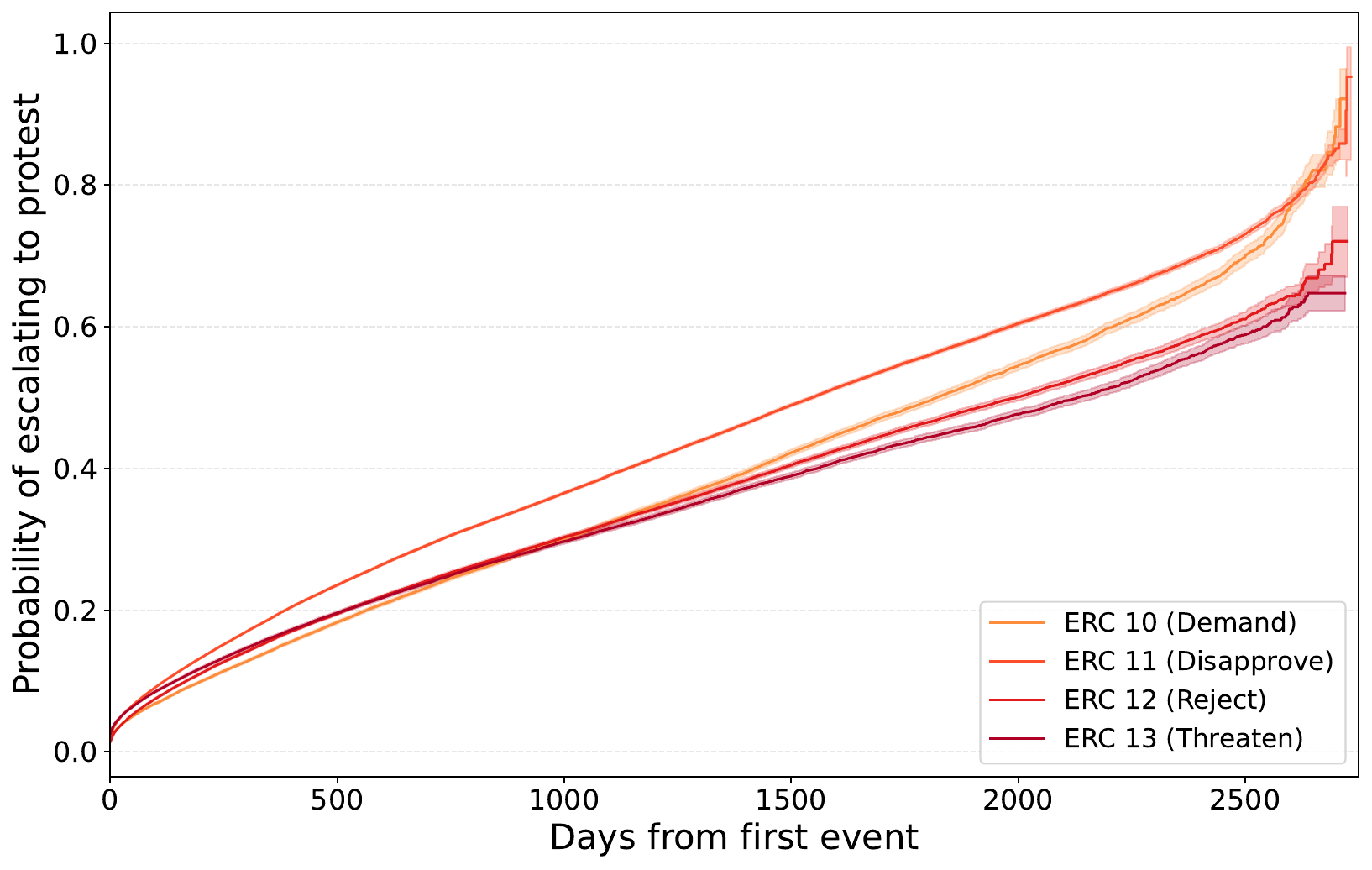}
        \label{fig:timegap_hlh}
    \end{subfigure}
    \caption{Supplementary plot showing the KM analysis result for all unrest event data}
    \label{fig:supplementary_plots}
\end{figure*}

\end{document}